\UseRawInputEncoding

\documentclass[
 aip,
 amsmath,amssymb,
 reprint
]{revtex4-1}
\usepackage{graphicx}
\usepackage{dcolumn}
\usepackage{bm}

\usepackage{xurl}
\usepackage{hyperref}
\usepackage[utf8]{inputenc}
\usepackage[T1]{fontenc}
\usepackage{mathptmx}
\usepackage{etoolbox}
\usepackage{color,xcolor}
\definecolor{red}{rgb}{0.8, 0.0, 0.0}
\definecolor{blue}{rgb}{0.0, 0.0, 0.8}
\draft

\newcommand{\rc}{r_{\mathrm{c}}}
\newcommand{\rp}{r_{\mathrm{p}}}
\newcommand{\Lc}{L_{\mathrm{c}}}
\newcommand{\Vs}{V_{\mathrm{stroke}}}
\newcommand{\ts}{t_{\mathrm{stroke}}}
\newcommand{\Abr}{A_{\mathrm{br}}}

\newcommand{\CaE}{\mathrm{Ca}_{E}}
\newcommand{\Cac}{\mathrm{Ca}_{\mathrm{crit}}}
\newcommand{\Rcrit}{R_{\mathrm{crit}}}
\newcommand{\KE}{K_{E}}
\newcommand{\pb}{p_{\mathrm{break}}}
\newcommand{\edot}{\dot{\varepsilon}}
\newcommand{\gdot}{\dot{\gamma}}
\newcommand{\Reb}{\mathrm{Re}_{b}}
\newcommand{\ReMR}{\mathrm{Re}_{\mathrm{MR}}}
\newcommand{\Oh}{\mathrm{Oh}}
\newcommand{\avg}[1]{\langle #1\rangle}

\begin{document}

\title{A population-balance model for bubble breakup in Tessari-type foaming of shear-thinning liquids}

\author{Aune Hyvönen}
\affiliation{Department of Applied Physics, Aalto University, P.O. Box 15600, 00076 Aalto, Espoo, Finland}
\author{Tero Mäkinen}
\email{tero.j.makinen@aalto.fi}
\affiliation{Department of Applied Physics, Aalto University, P.O. Box 15600, 00076 Aalto, Espoo, Finland}
\author{Muhammad Osman Nadeem Farooqui}
\affiliation{Department of Applied Physics, Aalto University, P.O. Box 15600, 00076 Aalto, Espoo, Finland}
\author{Isaac Y. Miranda-Valdez}
\affiliation{Department of Applied Physics, Aalto University, P.O. Box 15600, 00076 Aalto, Espoo, Finland}
\author{Juha Koivisto}
\affiliation{Department of Applied Physics, Aalto University, P.O. Box 15600, 00076 Aalto, Espoo, Finland}
\author{Mikko J. Alava}
\affiliation{Department of Applied Physics, Aalto University, P.O. Box 15600, 00076 Aalto, Espoo, Finland}

\date{\today}

\begin{abstract}
Wet foams as liquid precursors for bio-based solid foams may be produced by repeatedly forcing a gas--liquid mixture between two syringes through a narrow connector (Tessari method). We develop a stroke-resolved population-balance model of bubble fragmentation in this process for a shear-thinning continuous phase described locally by power law rheology. Each stroke exposes bubbles to a converging extensional flow at the connector entrance. Combining the extensional viscosity of the fluid with a capillary-number threshold and a near-threshold breakup-rate behavior yields a closed-form breakup probability per stroke that depends on a single exceedance parameter. The bubbles then break with a binary, volume-conserving breakup with a beta-distributed daughter fraction.
A minimal analytical theory shows that the number of strokes needed to reach the limiting bubble size is set by the daughter statistics
and the number of breakups allowed per stroke, with only a logarithmic dependence on rheology, and that the width of the limiting distribution is fixed by the daughter distribution alone. The full model, evaluated for aqueous methylcellulose solutions of 1--4~wt\%, shows that the concentration dependence of the limiting size is weak above 2~wt\% because the high-rate viscosities of the solutions converge. The model we have developed links controllable process parameters (stroke duration, transferred volume, connector radius, surface tension and rheology) to the evolution and limiting form of the wet-foam bubble-size distribution.
\end{abstract}

\maketitle

\section{Introduction}

\begin{figure*}
    \centering
    \includegraphics[width=\textwidth]{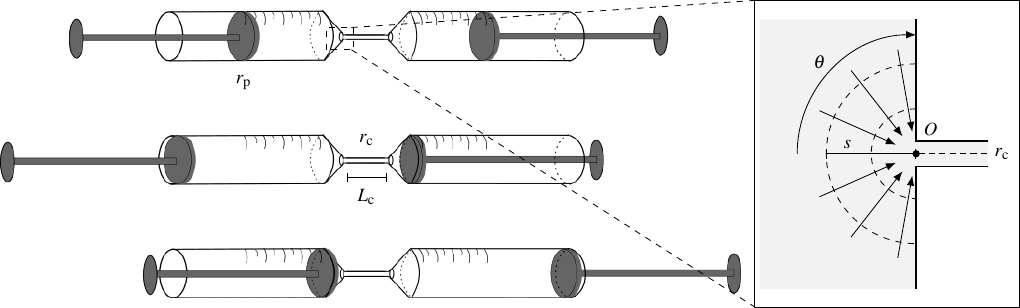}
    \caption{Schematic of the stroke-by-stroke foaming setup. A liquid
    suspension and a gas volume are repeatedly transferred between two syringes
    of plunger radius $\rp$ through a cylindrical connector of radius $\rc$ and
    length $\Lc$; the three panels show successive stages of one stroke, and
    each transfer is one discrete stroke of the population-balance model.
    Right: the converging flow at the connector entrance (dashed box, top
    panel), modeled as a radial sink with apex $O$ at the inlet occupying a cone
    of half-angle $\theta$, drawn for the hemispherical case $\theta=\pi/2$ used
    in the calculations. The dashed arcs are surfaces of constant spherical
    distance $s$ from the apex, on which the extension rate is constant.}
    \label{fig:stroke_model}
\end{figure*}

Bio-based foams are promising candidates for lightweight and sustainable
materials in applications such as packaging, cushioning, and insulation \cite{cervin2013lightweight, chen2023lightweight, ottenhall2018water, Kriechbaum2020,Lujan2022}.
Cellulose-based foams are especially attractive because cellulose is abundant,
renewable, biodegradable, and mechanically robust.\cite{mirandavaldez2024biobased,Dong2025} Previous work has shown that
cellulose derivatives, cellulose fibers, and lignin can be combined to produce
solid foams with tunable density, hydrophobicity, anisotropy, and mechanical
response \cite{reichler2021scalable,mirandavaldez2023foam,mirandavaldez2024biobased}.
In particular, methylcellulose-based foams reinforced with cellulose fibers and
lignin have been studied as possible substitutes for conventional plastic foams
\cite{mirandavaldez2024biobased,mirandavaldez2025accelerated}.

The final properties of a solid foam are strongly connected to its internal
cellular structure. Quantities such as bubble size, pore-size distribution,
cell-wall geometry, liquid fraction, and anisotropy influence the density,
stiffness, strength, and energy absorption of the dried material\cite{reichler2021scalable,Dong2025}. In foams more
generally, bubble size and liquid content are central structural quantities
controlling foam evolution, drainage, and coarsening \cite{B606780H,Pasquet2023,Requier2024}. Previous
experimental work on cellulose-based foams has reported closed-cell structures,
elongated pores, and direction-dependent mechanical behavior
\cite{reichler2021scalable,mirandavaldez2023foam}. These observations motivate
the need to understand the formation of
the wet foam from which the dry structure originates.

The foam-forming protocol considered here is the
Tessari-type syringe method \cite{Tessari2001}. A liquid suspension and a gas volume are placed in
two connected syringes, and the contents are repeatedly pushed back and forth
through a narrow connector
\cite{mirandavaldez2023foam,mirandavaldez2024biobased}. During each stroke, the
gas--liquid mixture experiences both strong shear in the connector and an
extensional deformation as the flow accelerates from the syringe barrel into
the narrow connector \cite{micklavzina2020microfluidic}. Large gas pockets or bubbles may therefore become unstable
and break into smaller bubbles, progressively changing the bubble-size
distribution of the wet foam \cite{SinghNarsimhan2022,Herrada2022}.
We expect the lessons we learn here to be transferable to other foam-making processes.

An essential feature of the precursor liquids considered here is their
shear-thinning rheology. Aqueous methylcellulose~(MC) solutions exhibit a
low-shear viscosity plateau followed by a broad shear-thinning regime, which at
sufficiently high shear rates is well approximated by a power law relating the shear stress~$\tau$ to the shear strain rate~$\gdot$,
$\tau=K\gdot^{\,n}$ with prefactor~K and exponent $n<1$
\cite{reichler2021scalable,buyukurganci2023shear,micklavzina2020microfluidic}.
Increasing MC concentration changes both the consistency and the strength of
shear thinning, and at high rates the flow curves of different concentrations
approach one another \cite{buyukurganci2023shear}. Similar rate-dependent
behavior occurs in other aqueous polymeric thickeners, including cellulose
derivatives and xanthan solutions \cite{benchabane2008rheological,dakhil2019infinite}.
The power law is used here as a local approximation over the large deformation
rates relevant to the syringe connector rather than as a description of the
complete flow curve. MC solutions can also show normal stresses and
viscoelastic effects at high deformation rates
\cite{buyukurganci2023shear,micklavzina2020microfluidic}; the present model
deliberately retains only the generalized-Newtonian, rate-dependent viscous
response.

The rheology is expected to influence breakup directly. For an imposed volume
flow rate $Q$ through a connector of radius $\rc$, the characteristic extension
rate in the entrance region scales as $\edot\sim Q/(\pi\rc^{3})$. Within the
power-law approximation the disruptive viscous stress scales as
$K\edot^{\,n}$, and the critical bubble radius set by the balance with surface
tension $\sigma$ scales as
\begin{equation}
\label{eq:rcrit_intro}
\Rcrit\sim\frac{\Cac\,\sigma}{K}\left(\frac{\pi\rc^{3}}{Q}\right)^{n}
\end{equation}
where $\Cac$ is the capillary number threshold for bubble instability.
Thus, increasing the high-rate prefactor tends to increase bubble breakup and
decrease the limiting bubble size. At the same time, $n<1$ implies that the
stress increases only sublinearly with the imposed flow rate, so that strongly
shear-thinning liquids should show a weaker dependence of characteristic bubble
size on stroke speed than a Newtonian liquid. Changes in concentration modify
both $K$ and $n$, and the net effect is controlled by their combined influence
on the high-rate stress rather than by the low-shear viscosity alone. Previous
calculations for droplets in power-law matrix fluids likewise show that the
continuous-phase rheology changes deformation and shifts the breakup threshold
\cite{wang2017powerlaw}. Experiments likewise show that a shear-thinning surrounding fluid can
substantially alter breakup dynamics\cite{Fragkopoulos2018}.

The size dependence of the capillary criterion also suggests a characteristic
stroke-wise evolution. Bubbles well above $\Rcrit$ have a high breakup
probability and are rapidly fragmented during the first strokes, whereas
breakup becomes progressively slower as the population approaches the critical
size. Repeated breakup should therefore produce an initially rapid decrease of
the mean bubble radius followed by a plateau. Because large bubbles are removed
preferentially while bubbles below the threshold survive, the same mechanism
also provides a size-focusing effect that narrows the bubble-size distribution.
The limiting size, the rate of approach to it, and the evolution of the
distribution width are therefore direct signatures of the role of shear-thinning
rheology in the foaming process.

Against this background, the aim of the present work is to develop a
stroke-resolved population-balance description of bubble fragmentation in
syringe-based foaming and to determine how the rheological parameters of a
shear-thinning continuous phase control the resulting bubble-size distribution.
The model combines an approximate description of the entrance extensional flow,
a capillary-number threshold for bubble instability, a finite breakup
probability for each stroke, and a volume-conserving daughter-size
distribution. Each stroke acts as a discrete update of the bubble population.
The purpose is not a first-principles description of the full foam-forming
process, but a simplified framework connecting process parameters---stroke
duration, transferred volume, connector radius, surface tension, and
rheology---to the evolving bubble-size distribution, as a step toward relating
the wet-foam bubble distribution to the pore structure and mechanical
properties of the dried foam. Recent work has already used rheological
information in data-driven predictions of the mechanical properties of
bio-based solid foams \cite{mirandavaldez2025accelerated}, and the present model
addresses the complementary process--structure link.

Population balances with breakage and coalescence kernels have long
described drop sizes in agitated dispersions\cite{coulaloglou1977description}, and
stroke- or pass-resolved versions are also well established:
emulsification in high-pressure homogenizers~\cite{vankova2007,raikar2009,raikar2010,hakansson2009,becker2014,dubbelboer2014}
and in rotor--stator and colloid mills~\cite{maindarkar2014,jasinska2014,carrillodehert2017}
is routinely modeled pass by pass, and the update used here, a diagonal survival
term plus a breakage-redistribution matrix, has the same structure as the
Broadbent--Callcott breakage-matrix and Markov-chain models of repeated
comminution~\cite{broadbent1956,berthiaux2000}. In those models, however, the
breakage frequency is a turbulent (or, for colloid mills, laminar-shear) kernel
with fitted parameters, integrated over an effective residence time or a set of
computational fluid dynamics compartments in each pass, whereas here the per-stroke breakup probability follows in closed form from the laminar extensional entrance flow of a power-law liquid and depends on the process variables only through a single exceedance
parameter $\xi$, which is what makes the analytical results of this paper possible.

The paper is organized as follows. Section~\ref{sec:exp} describes the
syringe setup and the rheology of the MC solutions. Section~\ref{sec:model}
builds the model in the order in which its ingredients enter: the kinematics of
one stroke, the extensional constitutive law, the capillary threshold, the
breakup-rate kernel, the per-stroke breakup probability, the daughter
distribution, and the population-balance update, followed by the validity
checks. Section~\ref{sec:theory} extracts a minimal analytical theory for the
size scale, rate, and size focusing of fragmentation. Section~\ref{sec:results}
presents the numerical results for the four MC concentrations and the
parameter sensitivity, and Sec.~\ref{sec:conclusions} concludes.

\section{Experimental system}
\label{sec:exp}

\subsection{Syringe foaming setup}
\label{sec:tessarisetup}

This section describes the foaming process that the model represents, but no actual bubble-size measurements are reported in this work.
The wet foam is produced with a Tessari-type syringe setup, shown schematically
in Fig.~\ref{fig:stroke_model}. Two syringes are connected by a cylindrical
connector of radius $\rc$ and length $\Lc$. Following the protocol of
Miranda-Valdez \emph{et al.}~\cite{mirandavaldez2023foam}, a liquid volume
$V_{\mathrm{liq}}=30\,\mathrm{mL}$ and an initial free gas volume
$V_{\mathrm{gas}}=30\,\mathrm{mL}$ are loaded, and the mixture is pushed back
and forth between the syringes. Each transfer from one syringe to the other is
one stroke, transferring the volume $\Vs=V_{\mathrm{liq}}+V_{\mathrm{gas}}=60\,\mathrm{mL}$
in a duration $\ts$. The connector is represented by a cylindrical channel with
$\rc=2\,\mathrm{mm}$ and $\Lc=4\,\mathrm{cm}$. All geometric and material
parameters used in the model are collected in Table~\ref{tab:params}.

\subsection{Rheology of the methylcellulose solutions}
\label{sec:rheo}

Aqueous MC solutions with concentrations ranging from
1 to 4~wt\% were prepared using high-viscosity-grade MC
powder, commercially available as Benecel MX-50000 cP (Ashland
Specialties, Belgium). A standardized hot--cold dispersion technique was
employed to ensure uniform dissolution. First, the polymer powder was
dispersed in a hot fraction of Milli-Q water ($\approx 80\,^{\circ}\mathrm{C}$)
and stirred using a magnetic stirrer at 600~rpm for 5~min. This initial
step exploits the inverse solubility of methylcellulose, allowing the
individual particles to be thoroughly wetted without causing premature
gelation or agglomeration.

Subsequently, the remaining room-temperature Milli-Q water was added,
maintaining a fixed hot-to-cold water volume ratio of 1:2. The mixing
vessel was then placed in an ice bath while stirring was continued at
400~rpm for 40~min. This cooling stage rapidly reduced the temperature of
the mixture below its gelation threshold, allowing the polymer chains to
fully hydrate and dissolve without lump formation. Finally, the solutions
were stored at $4\,^{\circ}\mathrm{C}$ for 24~h prior to measurement to
allow complete polymer swelling and de-aeration.
Each solution was prepared as a nominal 100-g batch, with 1--4~g of MC
used for the corresponding 1--4~wt\% solutions.

Steady shear-rate sweep experiments were performed using an Anton Paar
MCR 302 rheometer equipped with a concentric-cylinder bob-and-cup
geometry (CC17/P6, cup diameter 18.08~mm) at a fixed temperature of
$25\,^{\circ}\mathrm{C}$. The shear rate $\dot{\gamma}$ was varied
logarithmically from 0.01 to 100~s$^{-1}$ over 21 discrete points.
The corresponding steady-state shear stress $\tau$ and viscosity $\eta$ were recorded.

For each concentration, shear-rate sweeps were performed with the measurement time at each point set according to the inverse of the shear rate, ensuring at least one unit of deformation. Initial measurement times of 100, 150, and 200~s were evaluated at the lowest shear rate of 0.01~s$^{-1}$, corresponding to accumulated strains of 1, 1.5, and 2, respectively. For each sweep, the measurement time decreased logarithmically to a minimum of 0.5~s as the shear rate increased across the 21 measurement points. Negligible variation was observed among the resulting flow curves. Therefore, the reported data were obtained using an initial measurement time of 200~s.\\

\begin{figure}
    \centering
    \includegraphics[width=\columnwidth]{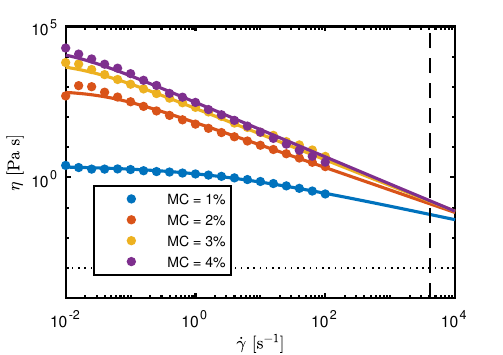}
    \caption{Steady-shear viscosity of aqueous methylcellulose solutions
    (symbols) and Carreau--Yasuda fits (lines), Eq.~\eqref{eq:CY}. The dashed vertical line corresponds to the point where the local power-law rheology is fitted, and the horizontal dotted line to the viscosity of water $\eta_\infty$.}
    \label{fig:rheology}
\end{figure}

Figure~\ref{fig:rheology} shows the steady-shear viscosity of aqueous MC
solutions at 1--4~wt\%. The data are described by the Carreau--Yasuda model \cite{YasudaArmstrongCohen1981}
\begin{equation}
\label{eq:CY}
\eta(\gdot)=\eta_{\infty}+(\eta_{0}-\eta_{\infty})
\left[1+(\lambda\gdot)^{a}\right]^{(n_{\mathrm{CY}}-1)/a},
\end{equation}
whose fitted parameters are listed in Table~\ref{tab:rheo}. The model of
Sec.~\ref{sec:model} uses a local power law, $\tau=K\gdot^{\,n}$, obtained as
the tangent of Eq.~\eqref{eq:CY} on logarithmic axes at the deformation rate
actually experienced by bubbles in the connector entrance. As shown in
Sec.~\ref{sec:kinematics}, this is the invariant rate $\sqrt{3}\,\edot_{0}$
with $\edot_{0}=\Vs/(\pi\rc^{3}\ts)\approx 2.4\times10^{3}\,\mathrm{s^{-1}}$,
i.e.\ $\sqrt{3}\,\edot_{0}\approx 4.1\times10^{3}\,\mathrm{s^{-1}}$ for
$\ts=1\,\mathrm{s}$. This rate lies significantly beyond the
measured range (due to the rheometer limitations), so the power-law parameters are an extrapolation of the fitted
Carreau--Yasuda curve. 
For 2--4~wt\% the power-law
regime is already established in the measured range, and for more dilute MC
solutions it has been observed to persist up to $10^5$~s$^{-1}$ without e.g.~a
second Newtonian plateau\cite{buyukurganci2023shear}.
The resulting $K$ and $n$ are given in
Table~\ref{tab:rheo}. A notable feature of the data is that the flow curves of
the 2--4~wt\% solutions converge at high rates, so that the high-rate stress,
and hence the breakup, is expected to depend only weakly on concentration in
that range \cite{buyukurganci2023shear}.
In this range the surface tension of MC is known to be approximately constant~\cite{nasatto2015methylcellulose}, around 55~mN/m.

\begin{table}
    \centering
    \caption{Process and material parameters used in the model. The values of the three model parameters $\Cac$, $\Abr$, and $q$ are the baseline values used in Sec.~\ref{sec:results} unless stated otherwise.}
    \label{tab:params}
    \begin{tabular}{llc}
        \hline\hline
        Symbol & Quantity & Value \\
        \hline
        $\rc$ & connector radius & $2\,\mathrm{mm}$ \\
        $\Lc$ & connector length & $4\,\mathrm{cm}$ \\
        $\rp$ & plunger (barrel) radius & $1.5\,\mathrm{cm}$ \\
        $V_{\mathrm{liq}}$ & liquid volume & $30\,\mathrm{mL}$ \\
        $V_{\mathrm{gas}}$ & initial gas volume & $30\,\mathrm{mL}$ \\
        $\Vs$ & transferred volume per stroke & $60\,\mathrm{mL}$ \\
        $\ts$ & stroke duration & $1\,\mathrm{s}$ \\
        $\sigma$ & surface tension & 55 mN/m \\
        $\rho_{c}$ & continuous-phase density & $10^{3}\,\mathrm{kg\,m^{-3}}$ \\
        $\theta$ & entrance cone half-angle & $\pi/2$ \\
        $\Cac$ & critical capillary number & $0.5$ \\
        $\Abr$ & breakup-rate prefactor & $1$ \\
        $q$ & daughter-distribution parameter & $4$ \\
        $R_{0}$ & initial bubble radius, $(3V_{\mathrm{gas}}/4\pi)^{1/3}$ & $19.3\,\mathrm{mm}$ \\
        \hline\hline
    \end{tabular}
\end{table}

\begin{table}
    \centering
    \caption{Rheological parameters of the MC solutions: Carreau--Yasuda
    parameters from the fits in Fig.~\ref{fig:rheology} and local power-law
    parameters $K$, $n$ from the tangent at $\sqrt{3}\edot_{0}$
    (Sec.~\ref{sec:rheo}).}
    \label{tab:rheo}
    \begin{tabular}{c|cccc|cc}
        \hline\hline
        MC (wt\%) & $\eta_{0}$ (Pa\,s) & $\lambda$ (s) & $a$ & $n_{\mathrm{CY}}$ &
        $K$ (Pa\,s$^{n}$) & $n$ \\
        \hline
        1 & 2.41                &   0.69 & 0.47 & 0.53 & 2.5 & 0.553 \\
        2 & $7.42 \times 10^2$  &  25.32 & 1.15 & 0.25 & 64.1 & 0.258 \\
        3 & $6.77 \times 10^3$  &  63.19 & 1.02 & 0.15 & 189.4  & 0.150 \\
        4 & $2.07 \times 10^4$  & 104.71 & 1.08 & 0.10 & 298.5  & 0.101 \\
        \hline\hline
    \end{tabular}
\end{table}

\section{Model}
\label{sec:model}

The foaming process is modeled as a sequence of discrete strokes. The stroke
number $m$ is the discrete time variable, and the state of the foam after
stroke $m$ is the bubble-size distribution $N^{(m)}(R)$. Each stroke has the
same duration $\ts$, transferred volume $\Vs$, and connector radius $\rc$, so
the imposed flow is identical from stroke to stroke; the mean volume flow rate
is $Q=\Vs/\ts$. The model is built in the following order: the kinematics of
one stroke fix the deformation rate seen by a bubble, the constitutive law
converts the rate into a stress, the capillary number compares that stress with
surface tension and defines a threshold, a rate law converts threshold
exceedance into a breakup probability per stroke, a daughter distribution
specifies the products, and a population balance propagates the distribution
from stroke to stroke.

\subsection{Kinematics of one stroke}
\label{sec:kinematics}

\paragraph*{Connector shear.}
The mean velocity in the connector is
\begin{equation}
\label{eq:U}
U=\frac{Q}{\pi\rc^{2}}=\frac{\Vs}{\pi\rc^{2}\ts}.
\end{equation}
For laminar pressure-driven flow of a power-law fluid in a circular tube the
wall shear rate is given by the 
the wall shear rate is given by the Rabinowitsch--Mooney relation\cite{BirdArmstrongHassager1987}
\begin{equation}
\label{eq:MR}
\gdot_{w}=\frac{3n+1}{4n}\,\frac{8U}{2\rc}
=\frac{3n+1}{n}\,\frac{\Vs}{\pi\rc^{3}\ts}.
\end{equation}
The connector shear is used below only for the laminar-flow check
(Sec.~\ref{sec:validity}); the breakup itself is attributed to the entrance
flow.\\

\paragraph*{Conical entrance contraction.}
Because $\rp\gg\rc$, fluid approaching the connector inlet is strongly
accelerated, and the deformation there is extensional. The converging region is
approximated as a cone of half-angle $\theta$ with apex at the inlet, through
which the flow is a radial sink of strength $Q$ (see Fig.~\ref{fig:stroke_model}). At spherical distance $s$ from
the inlet the speed is $v(s)=Q / \left[ 2\pi(1-\cos\theta)\,s^{2} \right]$ and the extension rate along a streamline then
\begin{equation}
\label{eq:cone}
\edot(s)=-\frac{dv}{ds}=\edot_{0}\left(\frac{\rc}{s}\right)^{3},
\end{equation}
with the inlet extension rate
\begin{equation}
\label{eq:eps0}
\edot_{0}=\frac{Q}{\pi(1-\cos\theta)\,\rc^{3}}
=\frac{1}{1-\cos\theta}\,\frac{U}{\rc}.
\end{equation}
For the hemispherical sink, $\theta=\pi/2$, the geometric factor is unity and
$\edot_{0}=n\gdot_{w}/(3n+1)$ by Eq.~\eqref{eq:MR}. 
The extension
rate decays as $s^{-3}$, so the deformation is concentrated within a few
connector radii of the inlet. The geometric factor $(1-\cos\theta)^{-1}$ enters
only through $\edot_{0}$. The hemispherical value is used throughout, and the
uncertainty in $\theta$ is one of the order-unity factors absorbed in the
breakup prefactor $\Abr$ introduced in Sec.~\ref{sec:kernel}.

Along a streamline $dt=-ds/v$, and hence, for any $\theta$,
\begin{equation}
\label{eq:hencky}
\edot\,dt=-\frac{2\,ds}{s}.
\end{equation}
The accumulated deformation is therefore a Hencky strain independent of the
flow rate, and the total strain available in the contraction,
$\varepsilon_{H}=2\ln(\rp/\rc) \approx 4.0$, is set by geometry alone.\\

\paragraph*{Invariant deformation rate.}
For a generalized-Newtonian fluid the viscosity depends on the magnitude of the
rate-of-strain tensor $\mathbf{D}$ through the invariant
$\gdot_{\mathrm{eff}}=\sqrt{2\mathbf{D}:\mathbf{D}}$. In simple shear
$\gdot_{\mathrm{eff}}=\gdot$, whereas in uniaxial extension with
$\mathbf{D}=\mathrm{diag}(\edot,-\edot/2,-\edot/2)$,
\begin{equation}
\label{eq:invariant}
\gdot_{\mathrm{eff}}=\sqrt{3}\,\edot .
\end{equation}
The rate at which the power-law tangent of the flow curve is taken in
Sec.~\ref{sec:rheo} is therefore $\sqrt{3}\edot_{0}$.

\subsection{Constitutive law in extension}
\label{sec:constitutive}

The continuous phase is a generalized-Newtonian shear-thinning fluid described
locally by the power law $\tau=K\gdot^{\,n}$, giving the viscosity
\begin{equation}
\label{eq:powerlaw}
\eta(\gdot)=K\gdot^{\,n-1},
\end{equation}
with prefactor $K$ and flow exponent $n<1$, both obtained from shear
measurements (Sec.~\ref{sec:rheo}). The stress relevant for breakup is the
extensional stress difference in the entrance flow. For a generalized-Newtonian
fluid in uniaxial extension the stress difference is
$\tau_{zz}-\tau_{rr}=3\eta(\gdot_{\mathrm{eff}})\,\edot$, and with
Eq.~\eqref{eq:invariant} this gives the extensional viscosity of the power-law
fluid \cite{BirdArmstrongHassager1987}
\begin{equation}
\label{eq:KE}
\eta_{E}(\edot)=3K\left(\sqrt{3}\,\edot\right)^{n-1}=\KE\,\edot^{\,n-1},
\end{equation}
with $\KE\equiv 3^{(n+1)/2}K$.
The Trouton ratio $\eta_{E}/\eta=3^{(n+1)/2}$ reduces to the Newtonian value 3
for $n=1$ and is smaller for shear-thinning fluids. The extensional stress at
the inlet is $\tau_{E}=\KE\edot_{0}^{\,n}$. All results below depend on the rheology only through
$\KE$ and $n$.

Equation~\eqref{eq:KE} neglects elastic stresses, which shear measurements cannot
establish. The published extensional data for MC are mixed, with apparent
extensional thinning in hyperbolic contractions\cite{micklavzina2020microfluidic} but Trouton ratios
well above three in filament thinning\cite{metaxas2020microfluidic}. We regard this as the
principal limitation of the model.

\subsection{Capillary number and critical radius}
\label{sec:capillary}

Breakup is assumed to occur when the viscous stress exerted by the continuous
phase overcomes the stabilizing effect of surface tension. The competition is
measured by the extensional capillary number built from the local,
rate-dependent stress,
\begin{equation}
\label{eq:CaE}
\CaE=\frac{\eta_{E}(\edot)\,\edot\,R}{\sigma}=\frac{\KE\edot^{\,n}R}{\sigma}.
\end{equation}
Along the approach to the inlet, Eq.~\eqref{eq:cone} gives
\begin{equation}
\label{eq:Caofs}
\CaE(s)=\CaE^{(0)}\left(\frac{\rc}{s}\right)^{3n},
\end{equation}
where the value attained at the inlet is
\begin{equation}
    \CaE^{(0)}\equiv\frac{\KE R}{\sigma}\left(\frac{\Vs}{\pi(1-\cos\theta)\rc^{3}\ts}\right)^{n} .
\end{equation}

Bubble breakup in extensional flow is characterized by a critical capillary
number $\Cac$ above which no steady bubble shape exists \cite{SinghNarsimhan2022}. For viscous drops this
threshold is well established and depends on the viscosity ratio and flow type
\cite{Grace1982,BentleyLeal1986, stone1994dynamics}. For an air bubble (vanishing viscosity ratio)
in creeping extensional flow, slender-body theory predicts an ever-increasing
threshold \cite{AcrivosLo1978}, and in practice breakup occurs through
tip-streaming and inertial effects that are not captured by the Stokes
description \cite{Herrada2022}. In addition, the shear-thinning matrix modifies the threshold
\cite{wang2017powerlaw}. 
For the small but finite viscosity ratios here,
$\eta_\mathrm{air}/\eta \approx 1$--$3\times10^{-4}$ at the operating rate, the
slender-body result
$\mathrm{Ca}_\mathrm{crit} \approx 0.148\,(\eta_\mathrm{air}/\eta)^{-1/6}$~\cite{AcrivosLo1978}
gives 0.6--0.7, which motivates the baseline value below.
$\Cac$ is therefore treated here as an
\emph{effective} parameter of order unity; the baseline value $\Cac=0.5$ is
used, and its influence is quantified by a sweep in Sec.~\ref{sec:sensitivity}.

It is convenient to introduce the dimensionless exceedance
\begin{equation}
\label{eq:xi}
\xi\equiv\frac{\CaE^{(0)}}{\Cac}
=\frac{\KE R}{\Cac\,\sigma}\left(\frac{\Vs}{\pi(1-\cos\theta)\rc^{3}\ts}\right)^{n} ,
\end{equation}
which is the single dimensionless number controlling breakup in the present
model. Breakup is possible only where $\CaE(s)>\Cac$, that is, within the
shell $\rc<s<s^{*}$ with $s^{*}=\rc\,\xi^{1/(3n)}$, which is non-empty only when
$\xi>1$. The radius at which $\xi=1$,
\begin{equation}
\label{eq:rcrit}
\Rcrit=\frac{\Cac\,\sigma}{\KE}\left(\frac{\pi(1-\cos\theta)\,\rc^{3}\,\ts}{\Vs}\right)^{n},
\end{equation}
separates bubbles that can break ($R>\Rcrit$) from those that cannot
($R<\Rcrit$); it is the bound on bubble radius set by the imposed stress
scale. 
Because the high-rate stresses $\tau_{E}$ of the 2--4~wt\% solutions are close
to one another, so are their critical radii.

\subsection{Breakup-rate kernel}
\label{sec:kernel}

The criterion $\xi>1$ states where breakup is possible, but not how fast it
proceeds. In the creeping-flow limit the only intrinsic inverse time scale
available to a bubble is the imposed deformation rate, so a law for a breaking rate~$g$ must take
the form
\begin{equation}
\label{eq:kernel_general}
g=\Abr\,\edot\,f\!\left(\frac{\CaE}{\Cac}\right),
\end{equation}
with $f$ dimensionless and $\Abr$ a constant of order unity.

The form of $f$ is a modeling hypothesis, motivated as follows. For viscous
drops in linear flows, the loss of steady shapes at $\Cac$ has the structure of
a saddle-node bifurcation: a stable, weakly deformed shape and an unstable,
elongated shape merge and annihilate at the threshold
\cite{BlawzdziewiczCristiniLoewenberg2002}. Near such a bifurcation the slow
dynamics of a deformation amplitude $D$ reduces to the normal form
$\dot{D}\propto\epsilon+D^{2}$ with $\epsilon\propto\CaE/\Cac-1$. For
$\epsilon>0$ no steady shape exists, but the trajectory must first traverse the
bottleneck left behind by the annihilated fixed points, which takes a time
proportional to $\epsilon^{-1/2}$. Identifying the breakup rate with the inverse
of this time gives
\begin{equation}
\label{eq:kernel}
g(s;R)=\Abr\,\edot(s)\left(\frac{\CaE(s)}{\Cac}-1\right)_{+}^{1/2},
\end{equation}
where the notation $(x)_{+}\equiv\max(x,0)$ has been used.
Whether an air bubble in a shear-thinning liquid crosses its breakup threshold
through a fold of this kind is not established, and the exponent $1/2$ should
be read as the simplest choice consistent with critical slowing down at a
threshold, rather than as a derived property of bubbles. Its consequence for
the integrated per-stroke probability is a near-threshold exponent of $3/2$
[used later in Eq.~\eqref{eq:pbreak_near}]. The numerical results are insensitive to this
choice except in the final approach to the plateau, and the prefactor $\Abr$ is
the only free parameter of the kernel.

In particular, the limiting distribution [Eq.~\eqref{eq:Ninf}] does not depend on the
kernel as long as $p_\mathrm{break} > 0$ above $R_\mathrm{crit}$ (the factors
$p_j$ cancel in $C(I-B)^{-1}$). The kernel and $A_\mathrm{br}$ affect only the
number of strokes needed to reach it and the late-stage CV.

\subsection{Breakup probability per stroke}
\label{sec:pbreak}

Let $S$ be the probability that a bubble has not broken. Along its trajectory
through the entrance region,
\begin{equation}
\label{eq:survival}
\frac{dS}{dt}=-g\,S,
\end{equation}
with $S=1$ far from the inlet,
so that the survival probability for one passage is $S=\exp(-\Lambda)$ with
$\Lambda=\int g\,dt$ along the path. Using Eq.~\eqref{eq:hencky} to convert the
time integral into an integral over $s$, and substituting
$w=\CaE(s)/\Cac=\xi(\rc/s)^{3n}$ from Eq.~\eqref{eq:Caofs}, gives
\begin{equation}
\label{eq:lambdaintegral}
\Lambda=\Abr\int_{\rc}^{\infty} (w-1)_{+}^{1/2}\,\frac{2\,ds}{s}
=\frac{2\Abr}{3n}\int_{1}^{\xi}\frac{\sqrt{w-1}}{w}\,dw .
\end{equation}
The flow rate has cancelled: it enters only through the upper limit $\xi$,
i.e.\ through the position of the threshold. The integral is elementary, and
the per-stroke breakup exponent is
\begin{equation}
\label{eq:Lambda}
\Lambda(R)=\frac{4\Abr}{3n}
\left[\sqrt{\xi(R)-1}-\arctan\sqrt{\xi(R)-1}\,\right]_{+},
\end{equation}
and finally the breaking probability is
\begin{equation}
\label{eq:pbreak}
\pb(R)=1-\exp\!\left[-\Lambda(R)\right].
\end{equation}
Near threshold,
\begin{equation}
\label{eq:pbreak_near}
\pb(R)\simeq\frac{4\Abr}{9n}\,\bigl(\xi-1\bigr)^{3/2},
\end{equation}
while for $\xi\gg1$ the exponent grows as $\Lambda\simeq(4\Abr/3n)\sqrt{\xi}$.
The exponent $3/2$ in Eq.~\eqref{eq:pbreak_near} is one unit larger than the
exponent $1/2$ of the local kernel, because the supercritical shell
$\rc<s<s^{*}$ shrinks to zero thickness as the threshold is approached: the size
of the region in which breakup can occur and the rate within it vanish
together.\\

\paragraph*{Entrance and exit passages.}
Each stroke contains two extensional events, the converging flow at the
connector entrance and the diverging flow at its exit. The diverging flow has
the same kinematic structure with the sign of the deformation reversed, and is
modeled here as an event equivalent to the entrance passage. Strictly the two
differ---the exit flow is biaxial rather than uniaxial extension, and a bubble
arriving there has been pre-deformed by the connector shear---but, since both
passages share the same $\xi$, the difference amounts to a factor between 1
and 2 in the exponent. 
The exit flow is also not the exact reverse of the entrance flow, as at these
Reynolds numbers it may separate into a jet. Since both passages act only on
bubbles with $\xi > 1$, this affects the breakup probability per stroke but not
the limiting distribution.
Accordingly, $\Abr$ in Eq.~\eqref{eq:Lambda} is
understood to account for both passages per stroke, together with the
order-unity uncertainties in the sink-flow approximation and the cone
geometry. The sweep over $\Abr$ in Sec.~\ref{sec:sensitivity} spans these
uncertainties. Note that the connector length $\Lc$ does not appear in
Eq.~\eqref{eq:pbreak}: the connector controls the residence time, but not the
breakup.

\subsection{Daughter distribution}
\label{sec:daughter}

Breakup is assumed binary and volume conserving. Let $V$ be the parent volume
and $X\in(0,1)$ the volume fraction assigned to one daughter, so that
$V_{1}=XV$ and $V_{2}=(1-X)V$. The fraction $X$ is drawn from the symmetric beta
distribution $X\sim\mathrm{Beta}(q,q)$, with density
\begin{equation}
\label{eq:beta}
f(X)=\frac{\Gamma(2q)}{\Gamma(q)^{2}}\,X^{q-1}(1-X)^{q-1},
\end{equation}
where $\Gamma$ denotes the gamma function and naturally $0<X<1$.
This choice restricts the daughter fractions to $(0,1)$, is symmetric in the
two daughters, and for $q>1$ favors nearly equal-volume breakup; larger $q$
means more equal daughters. For $q < 1$ the distribution is U-shaped, corresponding to a small bubble
splitting off from a large one. The daughter radii follow from volume conservation,
$R_{1}=X^{1/3}R$ and $R_{2}=(1-X)^{1/3}R$,
so that $R_{1}^{3}+R_{2}^{3}=R^{3}$. The baseline value is $q=4$.

\subsection{Population-balance update and limiting distribution}
\label{sec:pbe}

The bubble-size distribution is numerically advanced once per stroke on a logarithmic
radius grid (constant bin ratio $r_g = R_{i+1}/R_i$). The initial condition is a single bubble of
radius $R_{0} = (3V_{\mathrm{gas}}/4\pi)^{1/3}$, i.e.~a single spherical bubble containing the initial gas volume, 
at the bin with the index $i_0$, so $N^{(0)}_{i}=\delta_{i,i_{0}}$. Let $N^{(m)}_{i}$ be the
expected number of bubbles in bin $i$ after stroke $m$, $R_{i}$ the
representative radius of the bin, $e_{i,\pm}=R_{i}\,r_{g}^{\pm1/2}$ its edges,
and $p_{i}=\pb(R_{i})$. When a parent in bin $j$ breaks, the probability that a
given daughter lands in bin $i$ is, by the daughter radii,
\begin{equation}
\label{eq:Pij}
P_{ij}=F_{\beta}\!\left(\min\left\{1,\left(\frac{e_{i,+}}{R_{j}}\right)^{3}\right\}\right)
-F_{\beta}\!\left(\min\left\{1,\left(\frac{e_{i,-}}{R_{j}}\right)^{3}\right\}\right),
\end{equation}
with $F_{\beta}$ the cumulative distribution of $\mathrm{Beta}(q,q)$. The
expected population after one stroke is
\begin{equation}
\label{eq:update}
N^{(m+1)}_{i}=(1-p_{i})N^{(m)}_{i}+2\sum_{j}P_{ij}\,p_{j}\,N^{(m)}_{j},
\end{equation}
so $\mathbf{N}^{(m+1)}=\mathbf{A}\mathbf{N}^{(m)}$
with $A_{ij}=(1-p_{j})\delta_{ij}+2P_{ij}p_{j}$. The first term represents
bubbles that survive in their bin and the second the daughters generated from
bin $j$. Repeated multiplication by $\mathbf{A}$ gives the deterministic
evolution of the expected distribution.

With bins ordered by increasing radius, $P_{ij}=0$ for $i>j$, so $\mathbf{A}$ is
upper triangular. For $R_{\min}<\Rcrit<R_{0}$ there is an index $k_{0}$ such
that $p_{k}=0$ for all $k\le k_{0}$, and for a sufficiently fine grid,
$r_{g}<2^{2/3}$, the leading $k_{0}\times k_{0}$ block of $\mathbf{A}$ is the
identity (Appendix~\ref{app:limiting_distribution}). Writing
\begin{equation}
\mathbf{A}=\begin{pmatrix}\mathbf{I}_{k_{0}}&\mathbf{C}\\ \mathbf{0}&\mathbf{B}\end{pmatrix},
\qquad
\mathbf{N}^{(m)}=\begin{pmatrix}\mathbf{N}^{(m)}_{0}\\ \mathbf{N}^{(m)}_{+}\end{pmatrix},
\end{equation}
where $\mathbf{N}_{0}$ collects the non-breaking bins and $\mathbf{N}_{+}$ the
bins with $p_{i}>0$. The spectral radius of $\mathbf{B}$ is less than one and
the update converges to the limiting distribution
\begin{equation}
\label{eq:Ninf}
\mathbf{N}^{(\infty)}=\lim_{m\to\infty}\mathbf{A}^{m}\mathbf{N}^{(0)}
=\begin{pmatrix}\mathbf{N}^{(0)}_{0}+\mathbf{C}(\mathbf{I}-\mathbf{B})^{-1}\mathbf{N}^{(0)}_{+}\\ \mathbf{0}\end{pmatrix},
\end{equation}
which is supported entirely below $\Rcrit$ (Appendix~\ref{app:limiting_distribution}).

The normalized limiting distribution is practically independent of the initial
condition: for $q = 4$, single initial bubbles of radius $2R_\mathrm{crit}$ and
$R_0$ give limiting distributions that differ by less than $10^{-6}$ in total
variation distance.\\

The radius axis is discretized into 1000 logarithmically spaced bins between 1~$\mu$m and $R_0 = 19.3$~mm. This corresponds to a ratio of 1.0099 between adjacent bin centres, bin edges being at their geometric means. With these choices, the relative volume conservation error increases with the stroke count, but saturates at around $10^{-3}$.
The error arises from assigning daughters to bin centres and the fixed-pivot
technique\cite{kumar1996solution} would remove it, but at this resolution it is
negligible.
Supplementary material contains a more detailed grid convergence analysis with grids of 125 to 4000 bins.

\subsection{Validity checks}
\label{sec:validity}

The following checks delimit the regime in which the model is self-consistent.\\

\begin{figure}
    \centering
    \includegraphics[width=\columnwidth]{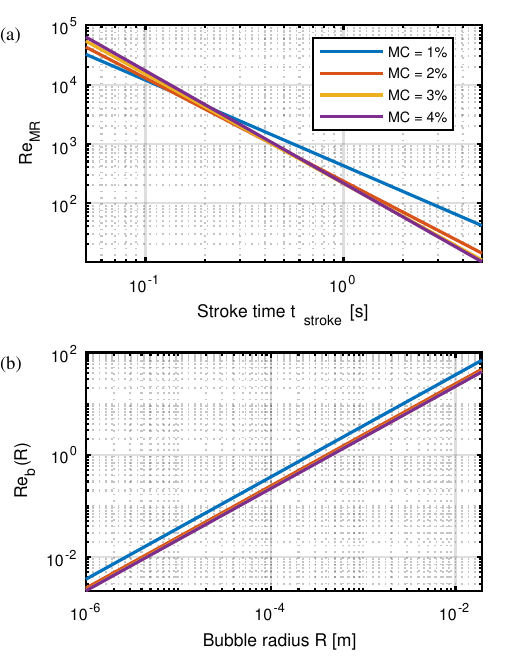}
    \caption{Flow-regime checks for the four MC solutions. 
    (a)~Metzner--Reed
    connector Reynolds number $\ReMR$ [Eq.~\eqref{eq:ReMR}] as a function of the
    stroke duration $\ts$. 
    (b)~Bubble-scale Reynolds number $\Reb(R)$ [Eq.~\eqref{eq:Reb}] as a
    function of bubble radius at $\ts=1\,\mathrm{s}$.}
    \label{fig:regimes}
\end{figure}

\paragraph*{Laminar connector flow.}
For a power-law fluid the appropriate pipe-flow Reynolds number is the
Metzner--Reed generalized Reynolds number \cite{MetznerReed1955}
\begin{equation}
\label{eq:ReMR}
\ReMR=\frac{\rho_{c}\,U^{2-n}(2\rc)^{n}}{K\,8^{\,n-1}\left(\dfrac{3n+1}{4n}\right)^{n}},
\end{equation}
for which the laminar--turbulent transition occurs near $\ReMR\approx2100$, as
for Newtonian fluids. The values for $\ts=1\,\mathrm{s}$ [Fig.~\ref{fig:regimes}(a)]
are 200--500, well within the laminar range. 
Strictly, $\mathrm{Re}_\mathrm{MR}$ refers to fully
developed flow. The development length from the correlation of Durst
\textit{et al.}~\cite{durst2005}, extended to power-law fluids~\cite{poole2007}, is about 5--9~cm, longer than $L_c$, so the connector
flow is still developing and $\mathrm{Re}_\mathrm{MR}$ is used here only as an
indicator that it is laminar.
Since $\ReMR\propto\ts^{\,n-2}$,
faster strokes increase $\ReMR$, and Fig.~\ref{fig:regimes}(a) shows the stroke
duration below which the connector flow would become transitional for each
concentration, around $t_{\rm stroke} = 0.25$~s. In that regime the entrance flow would be dominated by
turbulent stresses and the present viscous model would no longer apply.

\paragraph*{Inertia in the converging flow.} The breakup region is characterized
instead by a sink-flow Reynolds number at the inlet,
\begin{equation}
  \mathrm{Re}_{\rm s} = \frac{\rho_c\, v(r_c)\, r_c}{\eta(\sqrt{3}\,\dot\varepsilon_0)},
\end{equation}
with $v(s)$ from the conical entrance flow and $\eta$ evaluated from Eq.~\eqref{eq:CY}. For $t_\mathrm{stroke}=1$~s,
$\mathrm{Re}_s \approx 84$ at 1~wt\% and 27--37 at 2--4~wt\%. Along the approach
to the inlet $\mathrm{Re}(s) = \mathrm{Re}_s\,(r_c/s)^{4-3n}$, so $\mathrm{Re}_s$
is the largest value reached in the supercritical shell $r_c<s<s^*$, and inertia
there is moderate. Inertia does not modify the extension rate of Eq.~\eqref{eq:cone}
directly, because $\dot\varepsilon(s)$ follows from continuity alone once the
flow is radial. Inertia and the barrel end wall act instead through departures from
radial flow, most notably possible corner vortices, which would narrow the
effective converging region, corresponding to a smaller $\theta$.
\\

\paragraph*{Viscous bubble deformation.}
The kernel [Eq.~\eqref{eq:kernel}] is purely viscous and requires the bubble to
deform in a viscously dominated regime. Defining a bubble-scale Reynolds number
from the extensional stress $\tau_{E}=\KE\edot_{0}^{\,n}$ gives
\begin{equation}
\label{eq:Reb}
\Reb(R)=\frac{R\sqrt{\rho_{c}\tau_{E}}}{\eta_{E}(\edot_{0})}
\end{equation}
(implying $\Reb^{2}=\CaE / \Oh^{2}$,
with $\Oh= \eta_{E}(\edot_{0}) / \sqrt{\rho_{c}\sigma R}$),
where $\sqrt{\tau_{E}/\rho_{c}}$ is the velocity scale obtained by balancing
the imposed stress against an inertial stress. At the breakup threshold
$\Reb^{2}=\Cac/\Oh^{2}$, so the viscous description is self-consistent whenever
$\Oh^{2}\gg\Cac$. Figure~\ref{fig:regimes}(b) shows $\Reb(R)$ for the four
solutions; the crossover $\Reb=1$ occurs at radii around $2$-$5 \times 10^{-4}$~m. Therefore inertial effects become
appreciable only at $\CaE\gg\Cac$, where $\pb\to1$ and the form of the kernel no
longer influences the outcome. Since inertia lowers the true critical
capillary number, the model is conservative in this limit and underestimates
breakup.\\

\paragraph*{Shear versus extension.} The connector wall shear rate exceeds the
entrance extension rate by the factor $(3n+1)/n \approx 5$--$13$ [Eqs.~\eqref{eq:MR} and \eqref{eq:eps0}], which gives a wall-shear capillary number of 0.35--0.51 for a bubble of
radius $R_\mathrm{crit}$. For the viscosity ratios here the critical capillary
number in simple shear is however of order ten or more\cite{Grace1982}, much
larger than in extension. Bubbles near $R_\mathrm{crit}$ are thus far below
the shear threshold, and bubbles large enough to break in the connector are
strongly supercritical already at the entrance. Breakup within the connector is
therefore neglected: it could contribute to the early evolution, but not to the
limiting distribution.\\

\paragraph*{Strain budget.} The Hencky strain accumulated while a bubble is
supercritical is $\min[(2/3n)\ln\xi,\; 2\ln(r_p/r_c)]$ for $\xi > 1$, which
vanishes as $\xi \to 1$. The kernel's implicit assumption of unbounded strain,
and its neglect of the deformation history of the bubble, are therefore
adequate well above the threshold but become questionable in the final approach
to the plateau.\\

\paragraph*{Gas fraction and coalescence.} The gas volume fraction of 50\% lies below
random close packing (about 64\%), so during processing the bubbles are not
jammed and the mixture is a concentrated bubbly liquid rather than a foam.
Coalescence requires drainage of the liquid film between two bubbles during
their contact time, which in the entrance flow is of order
$1/\dot\varepsilon_0 \approx 0.4$~ms. In the viscous MC solutions drainage is
expected to be orders of magnitude slower, and coalescence is neglected. With
coalescence the long-time state would be a balance between breakup and
coalescence, so Eq.~\eqref{eq:Ninf} should be read as a breakup-limited distribution,
relevant for the usual range of stroke numbers.\\

\paragraph*{Variation between streamlines.} In a real contraction the extension rate
varies between streamlines. Since a bubble samples different streamlines on
successive strokes, the limiting cutoff is set by the largest extension rate
and remains sharp, but the approach to it is slower and the distribution at
intermediate $m$ broader than predicted. In the model this corresponds to a
smaller effective $A_\mathrm{br}$.

\begin{figure}
    \centering
    \includegraphics[width=\columnwidth]{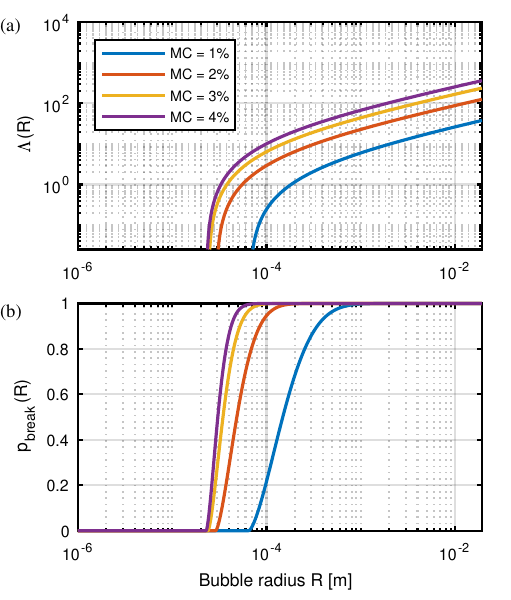}
    \caption{(a) Per-stroke breakup exponent $\Lambda(R)$ [Eq.~\eqref{eq:Lambda}]
    and (b) breakup probability $\pb(R)=1-e^{-\Lambda(R)}$ as functions of
    bubble radius for MC concentrations 1--4~wt\%, with $\Cac=0.5$ and $\Abr=1$.}
    \label{fig:pbreak}
\end{figure}

\section{Minimal analytical theory}
\label{sec:theory}

Before turning to the numerical solution, three properties of the model can be
obtained in closed form. They show how power-law shear thinning controls the
size scale, the rate, and the size focusing of fragmentation under repeated
contractional deformation, and they provide the reference against which the
numerical results are read.\\

\paragraph*{Size scale.}
The limiting distribution is supported below $\Rcrit$, Eq.~\eqref{eq:rcrit}.
Writing it in terms of the process variables,
\begin{equation}
\label{eq:rcrit_scaling}
\Rcrit=\frac{\Cac\,\sigma}{3^{(n+1)/2}K}
\left(\frac{\pi\rc^{3}}{Q}\right)^{n},
\end{equation}
gives immediately the two power-law exponents
$\frac{\partial\ln\Rcrit}{\partial\ln Q}=-n$,
and
$ \frac{\partial\ln\Rcrit}{\partial\ln\rc}=3n $.
The rheology enters through the high-rate stress $\KE\edot_{0}^{\,n}$ only. Two
consequences follow. First, a strongly shear-thinning liquid ($n\ll1$) has a
limiting bubble size that is nearly independent of stroke speed and connector
radius, in contrast to a Newtonian liquid ($\Rcrit\propto Q^{-1}\rc^{3}$).
Second, solutions whose flow curves converge at high rates have nearly equal
$\Rcrit$ regardless of their low-shear viscosities.\\

\paragraph*{Rate of approach.}
Far above threshold, $\xi\gg1$, every bubble breaks at every stroke. Under
binary breakup with the symmetric daughter distribution [Eq.~\eqref{eq:beta}], the
radius of a randomly chosen descendant after $m$ strokes is
$R^{(m)}=R_{0}\prod_{\ell=1}^{m}X_{\ell}^{1/3}$, so that
(Appendix~\ref{app:variance_all_break})
\begin{equation}
\label{eq:geometric}
\avg{R}_{m}=R_{0}\,\mu_{q}^{\,m},
\end{equation}
where $\mu_{q}\equiv\mathbb{E}[X^{1/3}]=B(q+\tfrac13,q) / B(q,q)$,
with $B$ being the beta function. The mean radius decays geometrically, at a rate
that depends on the daughter distribution alone: $\mu_{q}$ increases from
$0.750$ at $q=1$ to $2^{-1/3}\approx0.794$ as $q\to\infty$ (equal daughters),
so each stroke reduces the mean radius by a factor between $0.75$ and $0.79$.
The number of strokes needed to bring the initial bubble down to the critical
size is therefore
\begin{equation}
\label{eq:mstar}
m^{*}\simeq\frac{\ln(R_{0}/\Rcrit)}{\ln(1/\mu_{q})},
\end{equation}
which depends on the rheology only logarithmically through~$\Rcrit$. 
This estimate assumes at most one breakup per bubble per stroke. Allowing a
second breakup within a stroke roughly halves the number of strokes, without
changing the limiting distribution (Appendix~\ref{app:secondary_breakup}).
For
$R_{0}/\Rcrit\sim10^{2}$ and $q=4$ ($\mu_{4}=0.783$), $m^{*}\approx20$.  
Beyond $m^{*}$ the population sits near threshold,
where $\pb\propto(\xi-1)^{3/2}$ [Eq.~\eqref{eq:pbreak_near}], and the final
approach to the plateau is slow; the prefactor $\Abr$ controls only this
stage.\\

\paragraph*{Size focusing.}
In the certain-breakup regime the relative width of the distribution
\emph{grows}: from Appendix~\ref{app:variance_all_break} the squared
coefficient of variation is
$\mathrm{CV}_{m}^{2}=\bigl(\mathbb{E}[X^{2/3}]/\mu_{q}^{2}\bigr)^{m}-1$, which
increases with $m$ because $\mathbb{E}[X^{2/3}]>\mu_{q}^{2}$. Repeated random
binary breakup therefore broadens the distribution on its own; the narrowing
observed in the model is entirely a consequence of the threshold. Once the
population reaches $\Rcrit$, every bubble above the threshold breaks and its
daughters, $R=\Rcrit X^{1/3}$ to leading order, land below it, while bubbles
already below survive unchanged. The limiting distribution is therefore
confined to $(0,\Rcrit)$, with its bulk between $2^{-1/3}\Rcrit$ and $\Rcrit$,
and its width is that of a single daughter generation,
\begin{equation}
\label{eq:cvinf}
\mathrm{CV}_{\infty}\approx\mathrm{CV}\bigl[X^{1/3}\bigr]
=\sqrt{\frac{\mathbb{E}[X^{2/3}]}{\mu_{q}^{2}}-1},
\end{equation}
which equals $0.26$, $0.18$, $0.12$, $0.10$, and $0.085$ for $q=1,2,4,6,8$.
The relative width of the limiting distribution is thus set by the daughter
statistics and is, to this order, independent of the rheology; the rheology
sets only the scale $\Rcrit$. Equations~\eqref{eq:rcrit_scaling},
\eqref{eq:mstar}, and \eqref{eq:cvinf} summarize the roles of the three
model parameters: $\Cac$ (with $\KE$, $n$) sets the size, $q$ sets the width and
the approach rate, and $\Abr$ sets only the final approach.

\begin{figure}[ht!]
    \centering
    \includegraphics[width=\columnwidth]{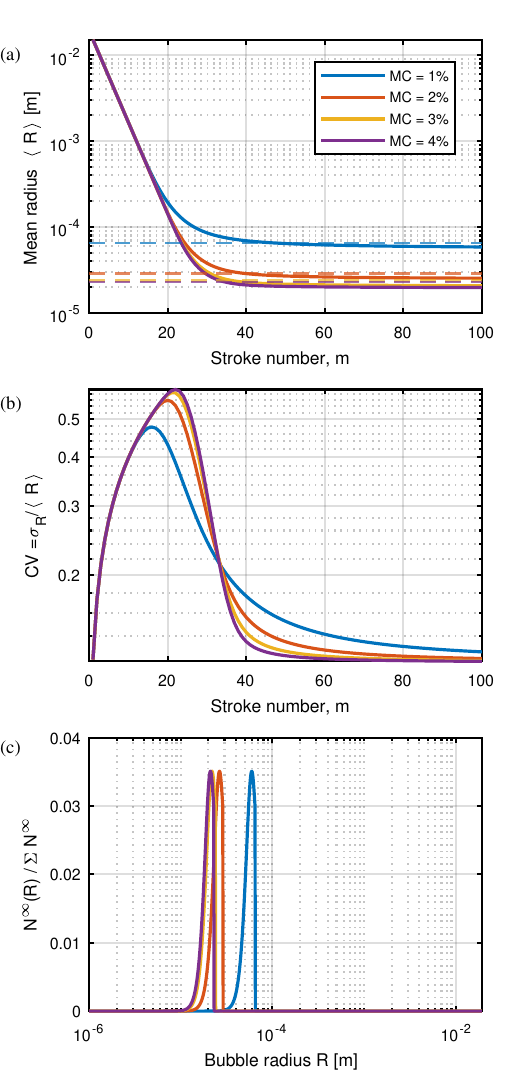}
    \caption{Stroke-wise evolution for MC concentrations 1--4~wt\%.  
    (a)~Mean radius $\avg{R}$ versus stroke number
    $m$ where the dashed line marks $\Rcrit$.
    (b)~Coefficient of variation $\sigma_{R}/\avg{R}$
    versus $m$. (c) Limiting distribution
    $N^{(\infty)}(R)$.}
    \label{fig:evolution}
\end{figure}

\begin{figure*}
    \centering
    \includegraphics[width=\textwidth]{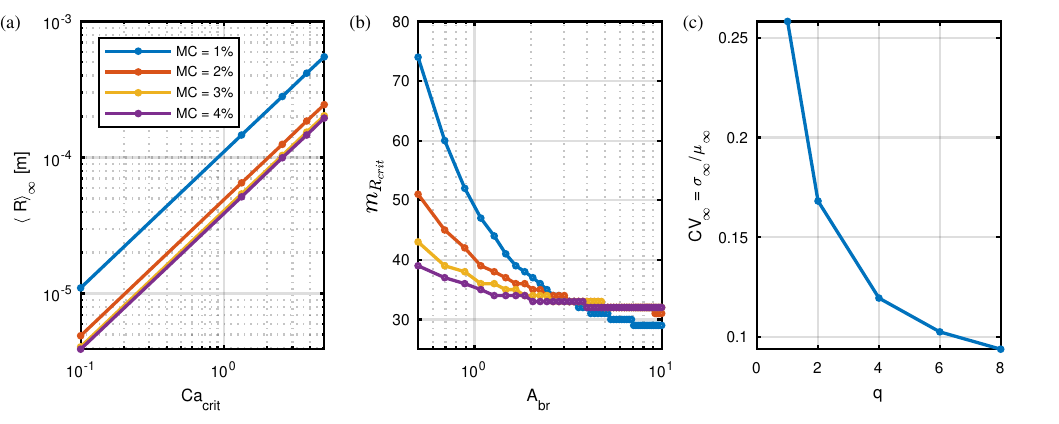}
    \caption{Parameter sensitivity for the four MC concentrations. 
    (a)~Plateau mean radius $\avg{R}_{\infty}$ versus $\Cac$. 
    (b)~Number of strokes $m_{R_{\rm crit}}$ to reach $\langle R \rangle = R_{\rm crit}$ versus $\Abr$. 
    (c)~Relative width $\mathrm{CV}_{\infty}$ of the limiting distribution versus $q$.}
    \label{fig:sensitivity}
\end{figure*}

\section{Model results and discussion}
\label{sec:results}

The model was evaluated for the four MC concentrations with the parameters of
Tables~\ref{tab:params} and \ref{tab:rheo}, i.e.\ $\ts=1\,\mathrm{s}$,
$\Cac=0.5$, $\Abr=1$, and $q=4$, unless stated otherwise.

\subsection{Breakup probability per stroke}
\label{sec:res_pbreak}

Figure~\ref{fig:pbreak}(a) shows the per-stroke breakup exponent $\Lambda(R)$,
Eq.~\eqref{eq:Lambda}, and Fig.~\ref{fig:pbreak}(b) the corresponding
probability $\pb(R)$. For all concentrations $\Lambda$ vanishes below $\Rcrit$
and grows as $\sqrt{\xi}\propto R^{1/2}$ far above it, producing a sharp
transition of $\pb$ from 0 to 1 over roughly a decade in $R$. The transition
shifts to smaller radii with increasing concentration, but the shift from 2 to
4~wt\% is small compared with that from 1 to 2~wt\%, reflecting the convergence
of the high-rate stresses.

\subsection{Stroke-wise evolution and limiting distribution}
\label{sec:res_evolution}

The mean radius [Fig.~\ref{fig:evolution}(a)] decreases geometrically during
the first approximately 20 strokes, following the certain-breakup law
[Eq.~\eqref{eq:geometric}], and then bends over to a
concentration-dependent plateau slightly below $\Rcrit$. The knee occurs at
$m\approx m^{*}$ of Eq.~\eqref{eq:mstar} for all concentrations, and the
plateau is largest for 1~wt\% and nearly identical for 2--4~wt\%.
All statistics here are number-weighted, but the surface-area- and volume-weighted
mean radii show practically the same behavior.

The coefficient of variation [Fig.~\ref{fig:evolution}(b)] first increases, as
predicted for unconstrained random binary breakup
(Sec.~\ref{sec:theory}), and then drops sharply as the population reaches the concentration-dependent
threshold, settling at $\mathrm{CV}_{\infty} \approx 0.12$ for $q=4$, close
to the single-generation estimate Eq.~\eqref{eq:cvinf}. This is the size-focusing
effect: repeated strokes not only reduce the characteristic bubble size but
narrow the distribution relative to its mean, and they do so only because of
the threshold.

The limiting distribution [Fig.~\ref{fig:evolution}(c)] is confined below
$\Rcrit$ with a sharp upper edge at $\Rcrit$ and a tail toward smaller radii
generated by unequal daughters, as anticipated in Sec.~\ref{sec:theory}. On a
logarithmic radius axis the four distributions have the same shape and differ
only by a horizontal shift equal to the shift of $\Rcrit$, which is the direct
statement that rheology sets the scale and the daughter distribution sets the
shape.

\subsection{Parameter sensitivity}
\label{sec:sensitivity}

The three model parameters were varied one at a time about the baseline:
$\Cac$ between 0.1 and 2.5, $\Abr$ between 0.5 and 10, and
$q\in\{0.5,1,2,4,6,8\}$. The full sets of curves are given in the supplementary
material, and Fig.~\ref{fig:sensitivity} condenses them into the three quantities
identified in Sec.~\ref{sec:theory}.

The plateau mean radius $\avg{R}_{\infty}$ is proportional to $\Cac$
[Fig.~\ref{fig:sensitivity}(a)], as required by Eq.~\eqref{eq:rcrit}, and is
independent of $\Abr$ and only weakly dependent on $q$. The uncertainty in the
effective critical capillary number of a bubble therefore translates directly
into a proportional uncertainty in the predicted bubble size, but not into a
change of the concentration ordering,
provided that
$\mathrm{Ca}_\mathrm{crit}$ is the same for all concentrations. The slender-body
scaling of Sec.~\ref{sec:capillary} suggests a variation of about 20\% between 1 and 4~wt\%,
small compared with the factor 2.8 between their critical radii but comparable
to the differences among the 2--4~wt\% solutions.

The number of strokes to reach the plateau~$m_{R_{\rm crit}}$ [Fig.~\ref{fig:sensitivity}(b)],
defined as the stroke at which $\avg{R} = \Rcrit$,
depends on $\Abr$ when $\Abr < 2$ and only weakly above it. 
The value of $m_{R_{\rm crit}}$ is mostly between 30 and 40, except for very low values of $\Abr$, or for the lowest MC concentration which gives $m_{R_{\rm crit}} > 40$ at $\Abr < 1.5$.
Because $\Abr$ also absorbs the entrance/exit and cone-geometry uncertainties, this confirms that those uncertainties affect $m_{R_{\rm crit}}$ like $\Abr$ does.

The relative width of the limiting distribution [Fig.~\ref{fig:sensitivity}(c)] decreases monotonically with $q$, following Eq.~\eqref{eq:cvinf}, and is the same for all four concentrations. 
Notably, even with the lowest value, $q=1$, the final polydispersity corresponds to standard deviation of only $\sim$25~\% of the mean bubble radius.
The daughter distribution thus controls the width of the wet-foam bubble population, and a measured $\mathrm{CV}_{\infty}$ provides a direct estimate of $q$ through Eq.~\eqref{eq:cvinf}.

\subsection{Discussion}
\label{sec:discussion}

The model reduces the influence of a shear-thinning continuous phase on
syringe foaming to a single exceedance parameter $\xi$, Eq.~\eqref{eq:xi},
and separates the roles of rheology and daughter statistics: rheology fixes the
scale $\Rcrit$ through the high-rate extensional stress, whereas the daughter
distribution fixes the rate of approach and the shape of the limiting
distribution. Two predictions are directly testable. First, because
$\Rcrit\propto\ts^{\,n}$ with $n\approx0.1$--$0.5$, 
doubling the stroke duration should increase the final bubble size only by the factor $2^n$, i.e.~by 47~\% at 1~wt\% and by less than 10~\% at 4~wt\%. A Newtonian liquid of comparable
viscosity would show a factor of two. Second, the final bubble sizes of the
2--4~wt\% solutions should be nearly equal, despite low-shear viscosities that
differ by orders of magnitude, because their flow curves converge at the
operating rate. 
Third, the limiting bubble size should not depend on the connector length $L_c$.
Imaging of a similar dried MC foams has shown a distribution peaked at around the bubble size of $2 \times 10^{-5}$m~\cite{mac2022measuring} or bubble radii up to around $10^{-4}$~m\cite{mirandavaldez2023foam}, which are in the correct ballpark compared to our numbers here, although dried foams are not directly comparable to the wet ones considered here, due to e.g.~bubble coalescence.

None of these predictions has yet been validated against wet-foam bubble-size
measurements. In such measurements $\mathrm{Ca}_\mathrm{crit}$ could be
determined from the limiting mean size at one condition, $q$
approximately from the limiting width, and $A_\mathrm{br}$ from the
number of strokes needed to reach the plateau, for a given number
of breakups per stroke (Appendix~\ref{app:secondary_breakup}). The dependences on stroke duration and
concentration then follow without further adjustment.

The main limitations are those listed in Sec.~\ref{sec:model}. The critical
capillary number of an air bubble in a shear-thinning liquid is an effective
parameter, and the near-threshold kernel is a hypothesis; both affect the
absolute size scale and the final approach but not the structure of the
results. Coalescence, gas compressibility, bubble--bubble interactions at
high gas fraction, and the viscoelasticity of MC solutions at high rates are
neglected.
The connector pressure drop, 0.18--0.34~bar for our parameters, compresses the
bubbles by 5--9\% in radius, which is small compared with the uncertainty in
$\mathrm{Ca}_\mathrm{crit}$.
The last of these is expected to matter most: elastic stresses in
the entrance flow would add to the disruptive stress and could be included by
replacing $\tau_{E}$ by a measured extensional stress at the same Hencky
strain.
An elastic enhancement similar for all concentrations would be absorbed in
$\mathrm{Ca}_\mathrm{crit}$, whereas a concentration- or rate-dependent one
would change the predicted concentration dependence and the stroke-duration
exponent $n$.

\section{Conclusions}
\label{sec:conclusions}

We have developed a stroke-resolved population-balance model for bubble
breakup in Tessari-type syringe foaming of shear-thinning liquids. The
converging flow at the connector entrance is the breakup event, and its extension
rate decays as the inverse cube of the distance from the inlet. For a
power-law fluid the accumulated breakup exponent per stroke has the closed
form of Eq.~\eqref{eq:Lambda}, in which the flow rate enters only through the
exceedance $\xi\propto\KE\Vs^{\,n}R/(\ts^{\,n}\rc^{3n})$. The model has three
parameters beyond the measured rheology and geometry: an effective critical
capillary number $\Cac$, a rate prefactor $\Abr$, and a daughter-distribution
parameter $q$.

A minimal analytical theory shows that $\Cac$ together with the high-rate
extensional prefactor $\KE=3^{(n+1)/2}K$ sets the limiting size,
$\Rcrit\propto\KE^{-1}(\ts/\Vs)^{n}$; that the number of strokes needed to reach
it, $m^{*}\simeq\ln(R_{0}/\Rcrit)/\ln(1/\mu_{q})$, 
depends on the rheology only logarithmically, and is reduced when several
breakups per stroke are allowed;
and that the relative width of the limiting distribution is that of
a single daughter generation, independent of rheology. The numerical solution
for 1--4~wt\% methylcellulose solutions confirms all three results and shows
that above 2~wt\% the limiting bubble size depends only weakly on concentration
because the high-rate viscosities converge. Shear thinning also makes the
limiting size weakly dependent on stroke speed, $\Rcrit\propto Q^{-n}$.
These dependences hold within the generalized-Newtonian description, but the neglect
of elastic stresses is the principal limitation of the model.

The model developed here links the controllable parameters of the foaming protocol to the
wet-foam bubble-size distribution and provides quantitative predictions for the
dependence on stroke duration and concentration that can be tested by imaging
the wet foam. 
It serves as a starting point for taking into account important phenomena in foams such as coarsening and drying of the foam.
Extending it to the pore-size distribution of the dried foam, considering the effects of different additives,
and including elastic stresses in the entrance flow, are also natural next steps.

\section*{Supplementary Material}

See Supplementary Material at [URL will be inserted by AIP] for grid convergence analysis and additional figures on the parameter sweeps of $q$, $\Cac$, and $\Abr$.

\begin{acknowledgments}
M.~J.~A. acknowledges support from the
Academy of Finland (Center of Excellence program, 278367 and 317464),
the Research Council of Finland (13361245),
and the Finnish Cultural Foundation.
T.~M., J.~K. and M.~A. acknowledge support from 
the FinnCERES flagship (151830423), 
Business Finland (211835, 211909, and 211989), and 
Future Makers programs.
J.~K. acknowledges funding from Academy of Finland (308235) and 
Business Finland (211715). 
T.~M. acknowledges funding from the Research Council of Finland (130265).
I.~Y.~M.-V. thanks the Vilho, Yrjö, and Kalle Väisälä Foundation of the Finnish Academy of Science and
Letters and the Finnish Foundation for Technology Promotion for personal funding.
The authors acknowledge the computational resources provided by the Aalto University School of Science “Science-IT” project. 
J.~K. and T.~M. acknowledge support from ARCHIBIOFOAM project. ARCHIBIOFOAM project has received funding from the European Union’s Horizon Europe research and innovation programme under grant agreement No 101161052. Views and opinions expressed are however those of the author(s) only and do not necessarily reflect those of the European Union or European Innovation Council and SMEs Executive Agency (EISMEA). Neither the European Union nor the granting authority can be held responsible for them.
\end{acknowledgments}

\section*{Author Declarations}

\subsection*{Conflict of Interest}

The authors have no conflicts to disclose.

\subsection*{Author Contributions}

\textbf{A.~H.}:~Conceptualization, Methodology, Software, Formal analysis, Investigation, Visualization, Writing -- original draft.
\textbf{T.~M.:}~Conceptualization, Methodology, Data curation, Formal analysis, Writing -- original draft.
\textbf{M.~O.~N.~F.:}~Investigation, Writing -- review \& editing.
\textbf{I.~Y.~M.-V.:}~Investigation, Supervision.
\textbf{J.~K.:}~Conceptualization, Funding acquisition, Supervision.
\textbf{M.~J.~A.:}~Conceptualization, Methodology, Formal analysis, Writing -- original draft, Funding acquisition, Supervision.

\subsection*{Data Availability Statement}
The code and data that support the findings of this study are openly available in Zenodo at
https://doi.org/10.5281/zenodo.24677748.

\appendix

\section{Limiting-distribution proof}
\label{app:limiting_distribution}

With the radius bins ordered from smallest to largest, binary breakup implies
$P_{ij}=0$ for $i>j$, so the update matrix $\mathbf{A}$ of Eq.~\eqref{eq:update}
is upper triangular, with diagonal entries
\begin{equation}
A_{ii}=(1-p_{i})+2P_{ii}p_{i}=1-(1-2P_{ii})p_{i}.
\end{equation}
For the logarithmic grid the bin edges are $e_{i,\pm}=R_{i}r_{g}^{\pm1/2}$, so
that by Eq.~\eqref{eq:Pij}
\begin{equation}
P_{ii}=F_{\beta}(1)-F_{\beta}\bigl(r_{g}^{-3/2}\bigr)=1-F_{\beta}\bigl(r_{g}^{-3/2}\bigr).
\end{equation}
For the symmetric distribution $\mathrm{Beta}(q,q)$, $F_{\beta}(1/2)=1/2$, and
hence $P_{ii}<1/2$ whenever $r_{g}^{-3/2}>1/2$, i.e.\ $r_{g}<2^{2/3}$. For
such a grid $1-2P_{ii}>0$, and since $0\le p_{i}\le1$,
\begin{equation}
A_{ii}=1-(1-2P_{ii})p_{i}\le1,
\end{equation}
where $0<A_{ii}<1$ if $p_{i}>0$.

Let $k_{0}=\max\{k:\ p_{k}=0\}$. Then $p_{i}=0$ for $1\le i\le k_{0}$, so the
first $k_{0}$ bins do not break, and since they cannot receive daughters from
smaller bins, the leading $k_{0}\times k_{0}$ block of $\mathbf{A}$ is the
identity:
\begin{equation}
\mathbf{A}=\begin{pmatrix}\mathbf{I}_{k_{0}}&\mathbf{C}\\ \mathbf{0}&\mathbf{B}\end{pmatrix},
\end{equation}
where $\mathbf{B}$ acts on the bins with $p_{i}>0$. The block $\mathbf{B}$ is
upper triangular, so its eigenvalues $\lambda_{i}$ are its diagonal entries, all of which
satisfy $|\lambda_{i}(\mathbf{B})|<1$; hence the spectral radius $\rho(\mathbf{B})<1$ and
$\mathbf{B}^{m}\to\mathbf{0}$ as $m\to\infty$.

With $\mathbf{N}^{(m)}=(\mathbf{N}^{(m)}_{0},\mathbf{N}^{(m)}_{+})^{\mathsf{T}}$
the block update is
\begin{equation}
\mathbf{N}^{(m+1)}_{0}=\mathbf{N}^{(m)}_{0}+\mathbf{C}\mathbf{N}^{(m)}_{+},
\end{equation}
so
$\mathbf{N}^{(m+1)}_{+}=\mathbf{B}\mathbf{N}^{(m)}_{+}$
and $\mathbf{N}^{(m)}_{+}=\mathbf{B}^{m}\mathbf{N}^{(0)}_{+}\to\mathbf{0}$: the
population of breaking bins vanishes. The accumulated contribution to the
non-breaking bins is
\begin{equation}
\mathbf{N}^{(\infty)}_{0}=\mathbf{N}^{(0)}_{0}+\sum_{m=0}^{\infty}\mathbf{C}\mathbf{B}^{m}\mathbf{N}^{(0)}_{+}
=\mathbf{N}^{(0)}_{0}+\mathbf{C}(\mathbf{I}-\mathbf{B})^{-1}\mathbf{N}^{(0)}_{+},
\end{equation}
where the geometric matrix series converges because $\rho(\mathbf{B})<1$.
This is Eq.~\eqref{eq:Ninf}.

\section{Certain breakup at every stroke}
\label{app:variance_all_break}

Assume that every bubble breaks at each stroke, with daughter volume fraction
$X\sim\mathrm{Beta}(q,q)$. For a parent of radius $R$ the daughter radii are
$RX^{1/3}$ and $R(1-X)^{1/3}$. By symmetry of the beta distribution, the radius
of a randomly chosen daughter has the same distribution as $R'=RX^{1/3}$.
After $m$ independent breakup steps,
\begin{equation}
R^{(m)}=R\prod_{\ell=1}^{m}X_{\ell}^{1/3},
\end{equation}
with the $X_{\ell}$ independent and identically distributed. Using
$\mathbb{E}[X^{r}]=B(q+r,q)/B(q,q)$ for $X\sim\mathrm{Beta}(q,q)$,
\begin{equation}
\mathbb{E}[R^{(m)}]=R\left[\frac{B(q+\tfrac13,q)}{B(q,q)}\right]^{m}=R\,\mu_{q}^{\,m},
\end{equation}
so that
\begin{equation}
\mathbb{E}\bigl[(R^{(m)})^{2}\bigr]=R^{2}\left[\frac{B(q+\tfrac23,q)}{B(q,q)}\right]^{m}=R^{2}\nu_{q}^{\,m},
\end{equation}
and therefore $\operatorname{Var}\bigl(R^{(m)}\bigr)=R^{2}\bigl(\nu_{q}^{\,m}-\mu_{q}^{\,2m}\bigr)$, and
\begin{equation}
\mathrm{CV}_{m}^{2}=\left(\frac{\nu_{q}}{\mu_{q}^{2}}\right)^{m}-1 .
\end{equation}
Since $\nu_{q}>\mu_{q}^{2}$ by Jensen's inequality, $\mathrm{CV}_{m}$ increases
with $m$: unconstrained random binary breakup broadens the distribution. The
$m=1$ value, $\mathrm{CV}_{1}=\sqrt{\nu_{q}/\mu_{q}^{2}-1}$, is the
single-generation width used in Eq.~\eqref{eq:cvinf}. Numerical values of
$\mu_{q}$ and $\mathrm{CV}_{1}$ for $q=1,2,4,6,8$ are $\mu_{q}=0.750$, $0.771$,
$0.783$, $0.786$, $0.788$ and $\mathrm{CV}_{1}=0.258$, $0.176$, $0.122$,
$0.098$, $0.085$.

\section{Secondary breakup within a single stroke}
\label{app:secondary_breakup}

The update of Eq.~\eqref{eq:update} lets each bubble break at most once per stroke. To
relax this, we follow the population along the entrance trajectory using the
coordinate $u = r_\mathrm{c}/s$, which runs from $u=0$ far upstream
to $u=1$ at the inlet. Since $\dot\varepsilon\,dt = 2\,du/u$ by Eq.~\eqref{eq:hencky}, the
breakup rate of Eq.~\eqref{eq:kernel} becomes a hazard per unit $u$,
\begin{equation}
  h(u,R) = \frac{2A_\mathrm{br}}{u}\left[\xi(R)\,u^{3n}-1\right]_+^{1/2},
  \label{eq:C_hazard}
\end{equation}
with cumulative value
\begin{equation}
  H(u,R) = \int_0^u h(v,R)\,dv = \frac{4A_\mathrm{br}}{3n}\left(z-\arctan z\right),
  \label{eq:C_cumhazard}
\end{equation}
where $z = [\xi(R)\,u^{3n}-1]_+^{1/2}$, so that $H(1,R)=\Lambda(R)$ recovers
Eq.~\eqref{eq:Lambda}.

A bubble in bin $j$ breaks within $du$ with probability $h(u,R_j)\,du$ and
sends on average $2P_{ij}$ daughters to bin $i$, with $P$ from Eq.~\eqref{eq:Pij}. The
expected bin populations $\mathbf{N}(u)$ therefore obey
\begin{equation}
  \frac{d\mathbf{N}}{du} = (2P-I)\,D_{h(u)}\,\mathbf{N},
  \label{eq:C_ode}
\end{equation}
with $D_{h(u)}=\mathrm{diag}[h(u,R_1),\dots,h(u,R_N)]$. We treat the loss term
exactly through the diagonal survival operator
\begin{equation}
  S(b,a) = \mathrm{diag}\!\left(e^{-[H(b,R_i)-H(a,R_i)]}\right), \qquad a<b,
  \label{eq:C_survival}
\end{equation}
and expand in the gain term $G(u) = 2P D_{h(u)}$. This gives
$\mathbf{N}(1) = \sum_{k\ge 0} T_k\,\mathbf{N}(0)$, where
$T_0 = S(1,0) = e^{-D_\Lambda}$ with $D_\Lambda = \mathrm{diag}[\Lambda(R_i)]$, and
\begin{equation}
  \begin{split}
    T_k = \int_{\Delta_k} & S(1,u_k)\,G(u_k)\,S(u_k,u_{k-1}) \\
      & \cdots G(u_1)\,S(u_1,0)\,d^k u
  \end{split}
  \label{eq:C_Tk}
\end{equation}
collects the histories with exactly $k$ successive breakups at
$\Delta_k = \{0<u_1<\dots<u_k<1\}$.

\begin{figure}
    \centering
    \includegraphics[width=\columnwidth]{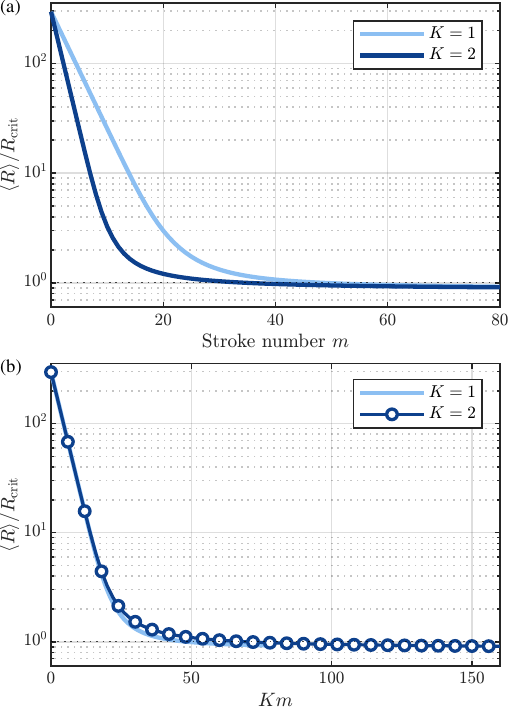}
    \caption{Normalized mean bubble radius $\langle R\rangle/R_\mathrm{crit}$ with at most one ($K=1$) or two ($K=2$) breakup generations per stroke, (a) against the stroke number $m$ and (b) against rescaled $Km$.}
    \label{fig:secondary_breakup}
\end{figure}

To allow at most $K$ generations per stroke, we keep $T_0,\dots,T_K$ and
replace the leftmost $S(1,u_K)$ in $T_K$ by $I$, so that the $K$th generation
survives to the inlet. For $K=1$, using
$\int_0^1 h(u,R_j)\,e^{-H(u,R_j)}\,du = 1-e^{-\Lambda(R_j)} = p_j$,
\begin{equation}
  A_1 = e^{-D_\Lambda} + \int_0^1 G(u)\,S(u,0)\,du = I + (2P-I)\,D_p,
  \label{eq:C_A1}
\end{equation}
with $D_p = \mathrm{diag}(p_j)$, which is Eq.~\eqref{eq:update}. For $K=2$, because $S$
and $D_{h(u)}$ are diagonal, the remaining integrals in $T_1$ and $T_2$ reduce
to the single matrix
\begin{equation}
    M_{ij} = \int_0^1 h(u,R_j)\,e^{-H(u,R_j)} 
       \left(1-e^{-[\Lambda(R_i)-H(u,R_i)]}\right) du,
  \label{eq:C_M}
\end{equation}
the probability that a parent in bin $j$ breaks during the stroke and that a
daughter of radius $R_i$ produced in that event breaks again before the inlet.
One finds $[T_1]_{ij} = 2P_{ij}(p_j - M_{ij})$ and
$[T_2]_{ij} = \sum_k 2P_{ik}\,2P_{kj}M_{kj}$ for the truncated $T_2$, so that
\begin{equation}
  A_2 = A_1 + (2P-I)\left[(2P)\odot M\right],
  \label{eq:C_A2}
\end{equation}
where $\odot$ is the elementwise product. The correction has the same form as
the breakup term in $A_1$: the first-generation daughters that break again,
$(2P)\odot M$, are removed and replaced by their own daughters.

Numerically, $M$ is evaluated on a grid $x_0<x_1<\dots<x_L$ in $x=\ln u$
spanning $[-30,0]$, with $L=8000$ subintervals and midpoints $\bar{x}_k$. Writing
$W_{jk} = e^{-H(e^{x_k},R_j)} - e^{-H(e^{x_{k+1}},R_j)}$ for the probability
that a parent in bin $j$ first breaks in subinterval $k$, and
$V_{ik} = 1-e^{-[\Lambda(R_i)-H(e^{\bar{x}_k},R_i)]}$ for the probability that
a daughter in bin $i$ born there breaks before the inlet,
\begin{equation}
  M \approx V\,W^{\mathsf{T}}.
  \label{eq:C_Mnum}
\end{equation}
Figure~\ref{fig:secondary_breakup} compares the two operators. A second generation roughly halves the
number of strokes needed to approach $R_\mathrm{crit}$, and plotted against
$Km$ the $K=1$ and $K=2$ curves nearly collapse.
With several breakups per stroke the exit passage is no longer equivalent to a
rescaling of $A_\mathrm{br}$ (Sec.~\ref{sec:pbreak}), since daughters formed at the
entrance can break again at the exit; two passages with one breakup each are
one realization of $K = 2$.

%

\end{document}


\title{Supplementary Material: A population-balance model for bubble breakup in Tessari-type foaming of shear-thinning liquids}

\author{Aune Hyvönen}
\affiliation{Department of Applied Physics, Aalto University, P.O. Box 15600, 00076 Aalto, Espoo, Finland}
\author{Tero Mäkinen}
\email{tero.j.makinen@aalto.fi}
\affiliation{Department of Applied Physics, Aalto University, P.O. Box 15600, 00076 Aalto, Espoo, Finland}
\author{Muhammad Osman Nadeem Farooqui}
\affiliation{Department of Applied Physics, Aalto University, P.O. Box 15600, 00076 Aalto, Espoo, Finland}
\author{Isaac Y. Miranda-Valdez}
\affiliation{Department of Applied Physics, Aalto University, P.O. Box 15600, 00076 Aalto, Espoo, Finland}
\author{Juha Koivisto}
\affiliation{Department of Applied Physics, Aalto University, P.O. Box 15600, 00076 Aalto, Espoo, Finland}
\author{Mikko J. Alava}
\affiliation{Department of Applied Physics, Aalto University, P.O. Box 15600, 00076 Aalto, Espoo, Finland}

\date{\today}

\begin{abstract}
This Supplementary Material contains results for the grid convergence and for sweeps of the model parameters $q$, $\Cac$, and $\Abr$.
\end{abstract}

\maketitle

\section{Grid convergence}
\begin{figure*}[htb]
\begin{tikzpicture}
    \node[inner sep=0pt, anchor=west] (img) at (0.025\textwidth, 0) {\includegraphics[width=\textwidth]{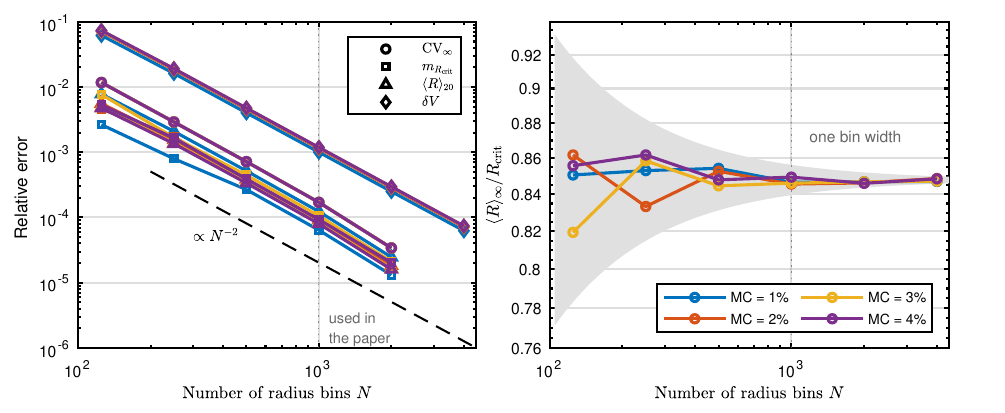}};
    \node[inner sep=0pt, anchor=south west] (alabel) at (0.03\textwidth, 0.17\textwidth) {(a)};
    \node[inner sep=0pt, anchor=south west] (blabel) at (0.51\textwidth, 0.17\textwidth) {(b)};
\end{tikzpicture}
\caption{Grid convergence for the four MC concentrations (colors as in the main text) with the
baseline parameters and one breakup per stroke. The radius axis has $N$ logarithmically spaced
bins between 1~$\mu$m and $R_0 = 19.3$~mm.
(a)~Relative difference from the $N = 4000$ result for the width $\mathrm{CV}_\infty$ of the
limiting distribution, the stroke number $m_{R_\mathrm{crit}}$ at which
$\langle R\rangle = R_\mathrm{crit}$ (interpolated in $\ln\langle R\rangle$ between strokes), and
the mean radius $\langle R\rangle_{20}$ after 20 strokes, together with the largest relative
gas-volume error $\delta V$ during 200 strokes. The dashed line shows $N^{-2}$ scaling.
(b)~Plateau radius $\langle R\rangle_\infty/R_\mathrm{crit}$ where the shaded band is one bin width
around the $N = 4000$ value.\\
\emph{Alt text:}~Two plots against the number of radius
bins for four methylcellulose concentrations. Errors in the distribution width, the number of
strokes, the mean radius, and the gas volume all fall in proportion to the inverse square of
the number of bins, and the plateau radius scatters within one bin width, which narrows as
bins are added.}
\label{fig:grid}
\end{figure*}

Figure~\ref{fig:grid} compares results for 125 to 4000 radius bins. The width of the limiting
distribution, the stroke number at which $\langle R\rangle = R_\mathrm{crit}$, and the mean
radius at a fixed stroke number converge as $N^{-2}$, and at $N = 1000$ they differ from
$N = 4000$ by less than $2\times10^{-4}$. The volume error $\delta V$ decreases at the same
rate. The plateau radius $\langle R\rangle_\infty/R_\mathrm{crit}$ does not converge
monotonically, because the breakup threshold is applied at bin centres: the smallest breaking
bin is the first one whose centre lies above $R_\mathrm{crit}$, so the effective cutoff
depends on where $R_\mathrm{crit}$ falls within that bin. It nevertheless stays within one bin
width of the finest-grid value, and for $N \ge 1000$ within 0.4\%.

\section{Sweep of $q$}

\begin{figure*}
    \centering
    \begin{tikzpicture}
        \node[inner sep=0pt, anchor=west] (img) at (0.025\textwidth, 0) {\includegraphics[width=0.975\textwidth]{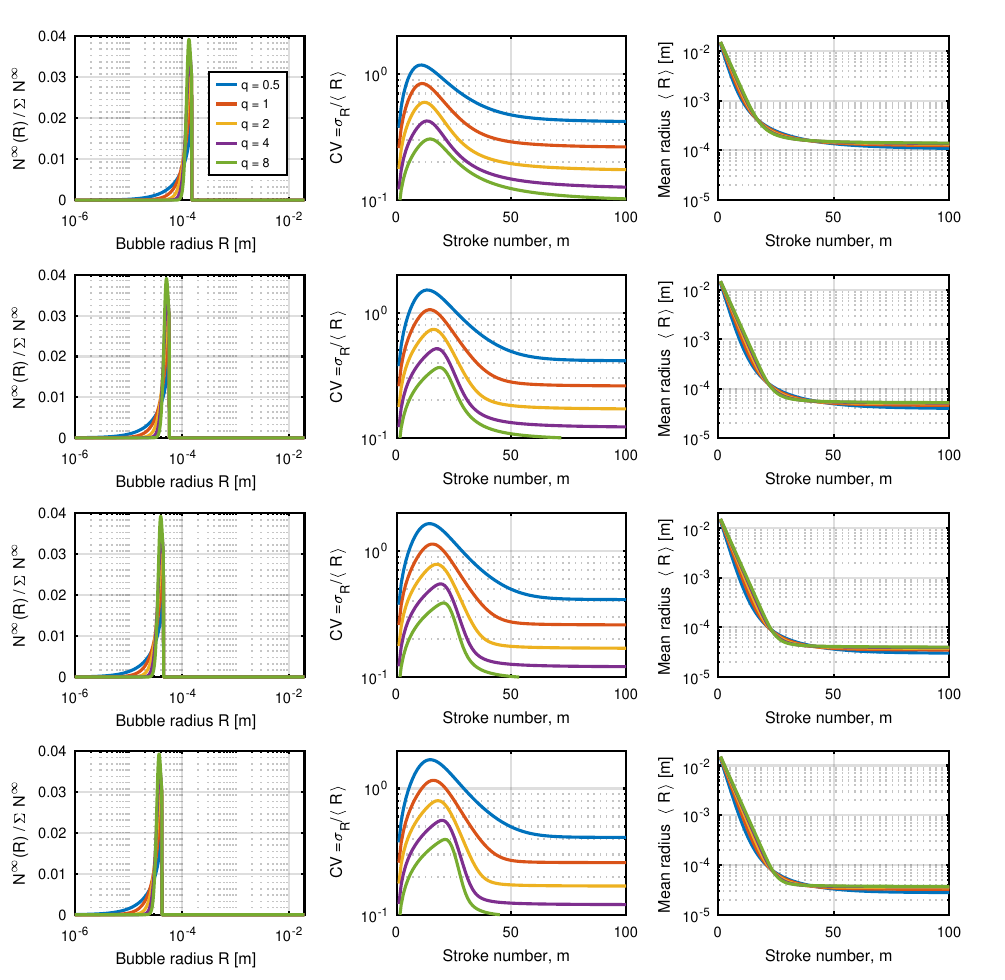}};
        \node[inner sep=0pt, anchor=north, rotate=90] (text1) at (0, 0.01\linewidth+0.35\linewidth) {1.0 wt.\% MC};
        \node[inner sep=0pt, anchor=north, rotate=90] (text2) at (0, 0.01\linewidth+0.115\linewidth) {2.0 wt.\% MC};
        \node[inner sep=0pt, anchor=north, rotate=90] (text3) at (0, 0.01\linewidth-0.115\linewidth) {3.0 wt.\% MC};
        \node[inner sep=0pt, anchor=north, rotate=90] (text4) at (0, 0.01\linewidth-0.35\linewidth) {4.0 wt.\% MC};
    \end{tikzpicture}
    \caption{Sweep of the $q$ parameter, with the rows corresponding to different MC concentrations and the columns to the limiting distribution of the bubble radii, the CV as a function of the stroke number~$m$, and to the mean radius $\langle R \rangle$ as a function of the stroke number.\\
    \emph{Alt~text:}~Grid of line plots with one row per methylcellulose concentration, showing limiting bubble-size distributions, coefficient of variation, and mean radius against stroke number for five values of the daughter-distribution parameter~$q$. Smaller values widen the small-size tail of the distribution and barely change the mean radius.}
    \label{fig:s1}
\end{figure*}

The results of varying $q \in \{ 0.5,1, 2, 4, 8 \}$, while keeping $\Cac = 0.5$ and $\Abr = 1.0$, are shown in Fig.~\ref{fig:s1}. The effect on the limiting distribution is small but clear: the low tail of the distribution widens with decreasing $q$. The effect looks similar in log-scale for different $\Rcrit$ (different MC concentrations), which can also be seen in the independence of CV on the concentration. The $q$ parameter also has a negligible effect on the evolution of the mean radius.

One can essentially consider three different regimes for the $q$ parameter. One is equal volume breakup in the limit $q \to \infty$, which our high value $q=8$ mimics. The second one is a uniform distribution of daughter volumes $q=1$, which we directly explore. The third one is the $q < 1$ regime where small bubbles are extracted from a larger one, which we probe by considering $q=0.5$. With our chosen set of $q$ values we therefore consider many different physical breakup phenomenologies, and show that the only effect they have is essentially on the width of the limiting distribution.

\section{Sweep of $\Cac$}
\begin{figure*}
    \centering
    \begin{tikzpicture}
        \node[inner sep=0pt, anchor=west] (img) at (0.025\textwidth, 0) {\includegraphics[width=0.975\textwidth]{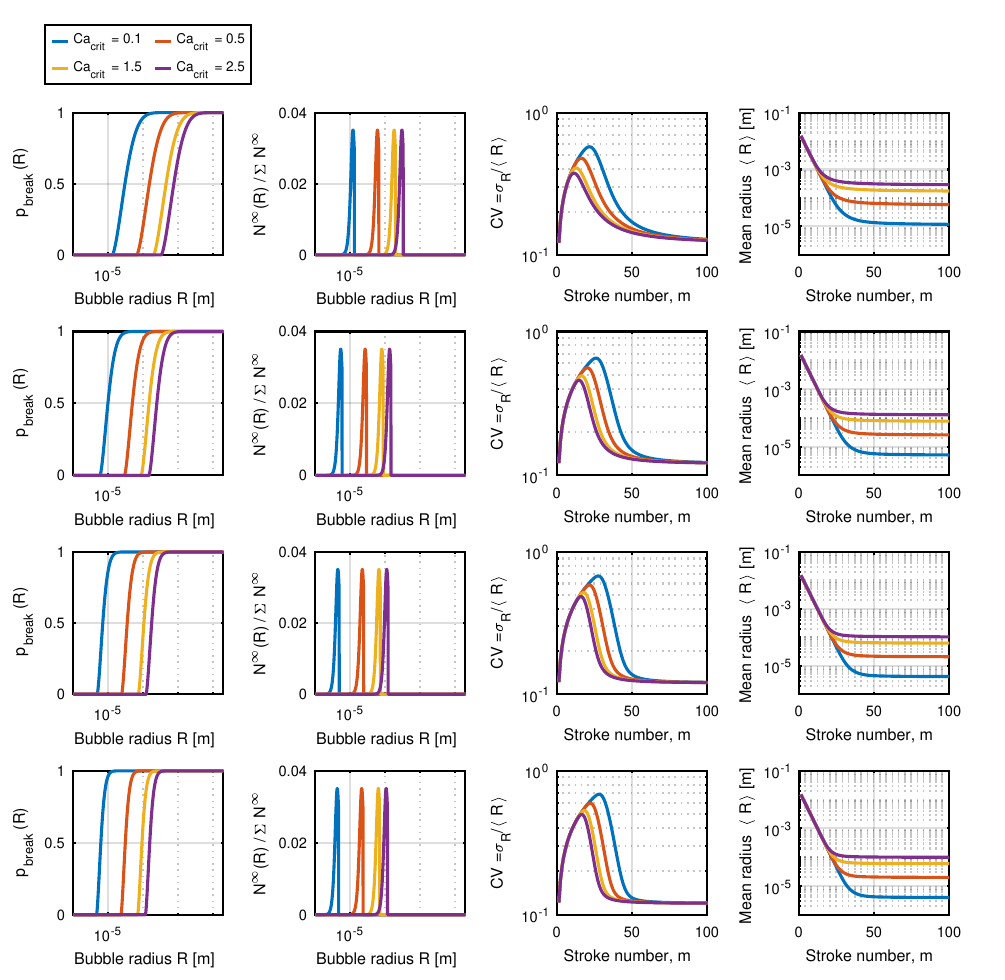}};
        \node[inner sep=0pt, anchor=north, rotate=90] (text1) at (0, -0.01\linewidth+0.32\linewidth) {1.0 wt.\% MC};
        \node[inner sep=0pt, anchor=north, rotate=90] (text2) at (0, -0.01\linewidth+0.11\linewidth) {2.0 wt.\% MC};
        \node[inner sep=0pt, anchor=north, rotate=90] (text3) at (0, -0.01\linewidth-0.11\linewidth) {3.0 wt.\% MC};
        \node[inner sep=0pt, anchor=north, rotate=90] (text4) at (0, -0.01\linewidth-0.32\linewidth) {4.0 wt.\% MC};
    \end{tikzpicture}
    \caption{Sweep of the $\Cac$ parameter, with the rows corresponding to different MC concentrations and the columns to the breakup probability as a function of the bubble radius, the limiting distribution of the bubble radii, the CV as a function of the stroke number~$m$, and to the mean radius $\langle R \rangle$ as a function of the stroke number.\\
    \emph{Alt~text:}~Grid of line plots with one row per methylcellulose concentration, showing breakup probability, limiting distribution, coefficient of variation, and mean radius for four values of the critical capillary number~$\Cac$. Larger values shift the breakup threshold and the plateau radius to larger sizes without significantly changing the curve shapes.}
    \label{fig:s2}
\end{figure*}

The results of varying $\Cac \in \{ 0.1, 0.5, 1.5, 2.5\}$, while keeping $\Abr = 1.0$ and $q=4$, are shown in Fig.~\ref{fig:s2}. Changing $\Cac$ moves $\Rcrit$, as can be clearly seen in the $p_{\rm break}$ and the limiting distribution. The shape of neither changes (in log-scale) noticeably. The effect of composition is also negligible in all of the figures. As $\Cac$ changes $\Rcrit$, it also changes the evolution of $\langle R \rangle$, but the general behavior stays the same: the initial slope of $\langle R \rangle$ vs $m$ is the same, and the curvature at the knee (before reaching the plateau close to $\Rcrit$) does not change dramatically.

\section{Sweep of $\Abr$}
\begin{figure*}
    \centering
    \begin{tikzpicture}
        \node[inner sep=0pt, anchor=west] (img) at (0.025\textwidth, 0) {\includegraphics[width=0.975\textwidth]{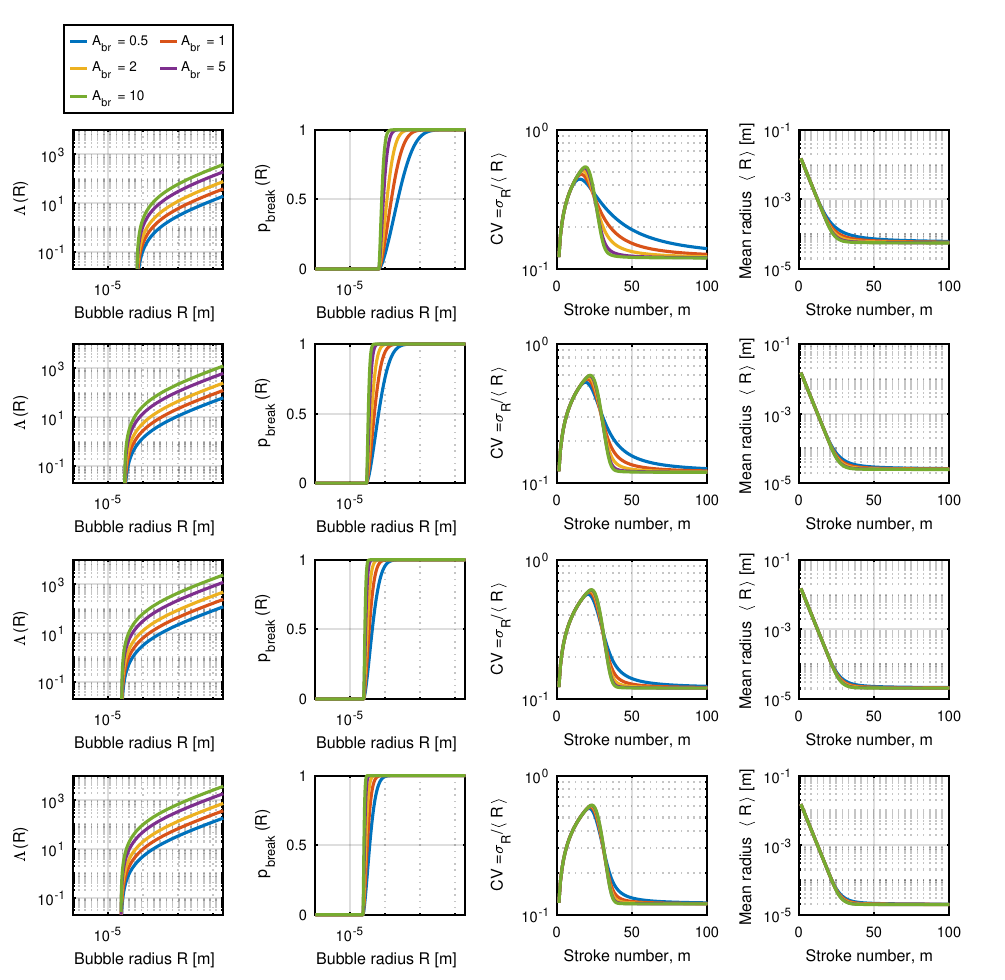}};
        \node[inner sep=0pt, anchor=north, rotate=90] (text1) at (0, -0.03\linewidth+0.31\linewidth) {1.0 wt.\% MC};
        \node[inner sep=0pt, anchor=north, rotate=90] (text2) at (0, -0.03\linewidth+0.105\linewidth) {2.0 wt.\% MC};
        \node[inner sep=0pt, anchor=north, rotate=90] (text3) at (0, -0.03\linewidth-0.105\linewidth) {3.0 wt.\% MC};
        \node[inner sep=0pt, anchor=north, rotate=90] (text4) at (0, -0.03\linewidth-0.31\linewidth) {4.0 wt.\% MC};
    \end{tikzpicture}
    \caption{Sweep of the $\Abr$ parameter, with the rows corresponding to different MC concentrations and the columns to the breakup rate exponent $\Lambda$ as a function of the bubble radius, breakup probability as a function of the bubble radius, the CV as a function of the stroke number~$m$, and to the mean radius $\langle R \rangle$ as a function of the stroke number.\\
    \emph{Alt~text:}~Grid of line plots with one row per methylcellulose concentration, showing breakup exponent~$\Lambda$, breakup probability, coefficient of variation, and mean radius for five values of the breakup-rate prefactor~$\Abr$. Larger values sharpen the probability transition and speed up the approach to the plateau, most visibly at low concentration.}
    \label{fig:s3}
\end{figure*}

The results of varying $\Abr \in \{ 0.5, 1.0, 2.0, 5.0, 10.0\}$, while keeping $\Cac = 0.5$ and $q=4$, are shown in Fig.~\ref{fig:s3}.
Increasing $\Abr$ increases the breakup rate $\Lambda$, and the MC concentration does not play a role in this increase. An increase in $\Abr$ also narrows the transition in $p_{\rm break}$, making it look more like a step function at large $\Abr$. The value of CV at higher $m$ also increases with decreasing $\Abr$, meaning that the bubble distribution stays more polydisperse. Lower $\Abr$ also gives a slightly lower curvature at the knee of the $\langle R \rangle$ vs $m$ curve.
All of the effects (except the one on $\Lambda$) are significantly larger at low MC concentrations.

